\documentclass[pdflatex,sn-mathphys-num]{sn-jnl}

\usepackage{silence}%
\usepackage{graphicx}%
\newcounter{extendeddatafigure}
\usepackage{multirow}%
\usepackage{amsmath,amssymb,amsfonts}%
\usepackage{amsthm}%

\usepackage[title]{appendix}%
\usepackage{xcolor}%
\usepackage{textcomp}%
\usepackage{manyfoot}%
\usepackage{booktabs}%
\usepackage{algorithm}%
\usepackage{algorithmicx}%
\usepackage{algpseudocode}%
\usepackage{listings}%

\theoremstyle{thmstyleone}%
\theoremstyle{thmstyletwo}%

\theoremstyle{thmstylethree}%

\begin{document}
\hypersetup{hypertexnames=false}
\renewcommand{\theHfigure}{main.\arabic{figure}}
\makeatletter
\def\toclevel@subparagraph{0}
\makeatother

\title[Autonomous design of a unified restoration architecture]{Knowledge-guided autonomous design and training of a unified architecture for fluorescence microscopy restoration}


\author[1]{\sur{Xianrui Zeng}}
\author[2]{\sur{Haofan Huang}}
\author[3]{\sur{Yizheng Chen}}
\author[4]{\sur{Minghao Liu}}
\author[5]{\sur{Yirui Zang}}
\author[1]{\sur{Junrong Deng}}
\author[1]{\sur{Zhangkai Xu}}
\author[1]{\sur{Siye Zhao}}
\author[1]{\sur{Pengfei Liu}}
\author[1,6]{\sur{Fei Yu}}

\author*[2,7,8]{\sur{Puxiang Lai}}\email{puxiang.lai@polyu.edu.hk}
\author*[1]{\sur{Yang Du}}\email{yangdu@ucas.ac.cn}

\affil[1]{\orgname{Hangzhou Institute for Advanced Study, University of Chinese Academy of Sciences}, \orgaddress{\city{Hangzhou}, \postcode{310024}, \country{China}}}

\affil[2]{\orgdiv{Department of Biomedical Engineering}, \orgname{The Hong Kong Polytechnic University}, \orgaddress{\city{Hong Kong SAR}, \country{China}}}

\affil[3]{\orgdiv{Laboratory of Electric Power Intelligent Sensing Technology and Application}, \orgname{China Electric Power Research Institute}, \orgaddress{\city{Beijing}, \country{China}}}

\affil[4]{\orgname{ZODA}}

\affil[5]{\orgdiv{Department of Thoracic Surgery}, \orgname{Shanghai Pulmonary Hospital, School of Medicine, Tongji University}, \orgaddress{\city{Shanghai}, \postcode{200433}, \country{China}}}

\affil[6]{\orgname{Shanghai Institute of Optics and Fine Mechanics, Chinese Academy of Sciences}, \orgaddress{\city{Shanghai}, \postcode{201800}, \country{China}}}

\affil[7]{\orgname{Photonics Research Institute, The Hong Kong Polytechnic University}, \orgaddress{\city{Hong Kong SAR}, \country{China}}}

\affil[8]{\orgname{The Hong Kong Polytechnic University Shenzhen Research Institute}, \orgaddress{\city{Shenzhen}, \country{China}}}


\abstract{Learning-based restoration reveals subcellular structures obscured in fluorescence images acquired at low photon counts or limited spatial resolution. Designing and tuning networks across imaging conditions, however, requires optical expertise and extensive manual iteration. Here we present AutoFMIR, a multi-agent system that autonomously designs and trains a unified architecture for fluorescence microscopy restoration. Drawing on text, diagrams and calibrated principles from 8,000 papers, the agents proposed, scored and trained 15 candidates over five generations, applying dreaming-inspired offline memory consolidation to earlier training records before the final round. The top-ranked network, G5, unites root-mean-square normalization, explicit noise estimation, learnable spline variance stabilization and a noise-modulated U-Net with dual heads. On BioSR, agent supervision improved mean validation peak signal-to-noise ratio (PSNR) by 0.46~dB over manual tuning across three paired runs. Trained per task, G5 outperformed specialized and pretrained baselines on BioSR super-resolution, three-modality FMD denoising and stimulated emission depletion deblurring.}





\maketitle

\section{Introduction}\label{sec1}

Resolving subcellular dynamics by fluorescence microscopy requires high spatial and temporal resolution at light doses that preserve cell physiology~\cite{chen2014lattice,fu2026mosaic}. In wide-field, confocal and two-photon microscopy, shortening the acquisition at fixed excitation limits motion blur but reduces detected photons, making signal-dependent shot noise and detector readout noise prominent~\cite{weigert2018care,li2023deepcadrt,mandracchia2020acsn}. Increasing excitation to compensate accelerates photobleaching and induces phototoxicity~\cite{zhang2023deepsemi,delrosario2025photofitt}. Light exposure also constrains the recovery of fine detail in super-resolution microscopy. In structured illumination microscopy (SIM), patterned excitation extends the accessible range of spatial frequencies~\cite{gustafsson2000sim,qiao2021biosr}, but reconstruction at low photon counts amplifies noise at high spatial frequencies~\cite{smith2021sim,jin2020lowlight}. In stimulated emission depletion (STED) microscopy, reducing depletion power to limit photodamage broadens the effective point-spread function (PSF)~\cite{klar2000sted,lukinavicius2024stedprimer,kilian2018photodamage,ebrahimi2023sted}. Restoring fine structure across these modalities entails separating weak fluorescence from noise, recovering sub-diffraction spatial frequencies and reversing optical blur.

In classical image restoration, collaborative filtering exploits similarities among image patches to suppress noise~\cite{dabov2007bm3d}, whereas regularized deconvolution uses the microscope's PSF to estimate the underlying fluorescence distribution~\cite{wernersson2024deconwolf,laasmaa2011deconvolution}. Deep neural networks incorporate models of image formation~\cite{li2022imageformation}, as in computational aberration correction~\cite{kang2024cocoa,kang2026neat}, and learn directly from image data to perform denoising~\cite{krull2019noise2void,li2021deepcad,wang2025fast}, super-resolution~\cite{qiao2021biosr,qiao2023rdl,liu2026ssrsim} and cross-modality restoration~\cite{wang2019crossmodality,chen2021rcan}. Across biomedical optics more broadly, physical, chemical and computational strategies are increasingly combined, with physics-informed AI reconstruction offering improved robustness while still requiring validation against ground truth~\cite{pang2026deep}. Models such as UniFMIR and FluoResFM extend this approach through pretraining across restoration tasks~\cite{ma2024unifmir,lu2026fluoresfm}. On full-field BioSR images, however, LargePNet trained directly for that task with an architecture aggregating large-view image statistics outperformed fine-tuned UniFMIR~\cite{hou2026largepnet}. This comparison shows that a well-designed shared architecture trained separately per task can surpass cross-task pretraining, yet crafting such an architecture remains a major bottleneck. Deciding how to model signal-dependent noise, aggregate multiscale context and preserve fine structure across distinct degradations requires dual expertise in optical physics and network engineering, and validating each architectural and optimization choice demands extensive manual iteration and hyperparameter tuning~\cite{belthangady2019review,vonchamier2021zerocost}.

Large language model (LLM)-based agents can automate both literature-grounded architecture design and iterative empirical optimization. More broadly, AI for Science is shifting from isolated analytical tools toward closed-loop workflows spanning literature research, data analysis, hypothesis formulation, experimental execution, report generation and autonomous evolution~\cite{xu2026ai}. Recent systems synthesize scientific evidence via retrieval-augmented generation (RAG)~\cite{lewis2020rag,asai2026openscholar}, draw on published designs to guide architecture search for image classification~\cite{sakuma2026fairnad} and refine executable programs from measured performance~\cite{romeraparedes2024funsearch,aygun2026era}. In fluorescence restoration, however, a higher image-wide score can coincide with the loss of a faint filament, and changes that improve denoising do not automatically resolve closely spaced structures in blurred or diffraction-limited images. Comparing architectural errors across successive training runs can reveal which noise-estimation and multiscale operations generalize, yet relevant observations dispersed across long training histories become difficult for LLMs to retrieve reliably~\cite{liu2024longcontext}. Offline memory consolidation, grounded in complementary learning systems theory~\cite{mcclelland1995cls} and recent sleep- or dreaming-inspired language-agent memory mechanisms~\cite{ye2026autodreamer,shinde2026scm}, separates rapid online exploration from an offline dreaming phase that distills earlier runs into structured rules on which design choices to retain, avoid or test further. This raises a central scientific question: can agents combine retrieved optical knowledge with consolidated training memory to autonomously design a shared, physics-aware restoration architecture and supervise its task-specific training to match or surpass expert-engineered baselines across distinct fluorescence degradations?

Here we present AutoFMIR, a multi-agent system that autonomously designs, evaluates and trains a unified architecture for fluorescence microscopy restoration. Its three-stream knowledge base combines structured full text and visually parsed network diagrams from 8,000 papers with task-directed distillations and expert-calibrated design principles linking optical degradations to candidate restoration operations (G1--G5). Over five generations, the agents proposed and trained 15 candidate architectures, progressively expanding retrieval sources across G1--G4 before applying dreaming-inspired offline memory consolidation in G5 to distill the training records of the first 12 candidates into four structured memory categories. An LLM panel ranked the candidates within each generation before training. We then evaluated the trained model with the highest panel score in each generation. The highest-ranked fifth-generation design, G5, unites root-mean-square normalization, explicit noise estimation, a learnable spline variance-stabilizing transform and a feature-wise linear modulation (FiLM)-conditioned U-Net with dual restoration heads. Across three independent paired runs on BioSR, agent-supervised training of G5 increased mean validation peak signal-to-noise ratio by 0.46~dB relative to manual tuning. Trained with task-specific weights, G5 outperformed specialized and pretrained baselines on BioSR 2$\times$ super-resolution with SIM references~\cite{qiao2021biosr}, wide-field, confocal and two-photon denoising on the Fluorescence Microscopy Denoising (FMD) benchmark~\cite{zhang2019fmd} and simulated low-depletion-power STED deblurring~\cite{hou2026largepnet}.

\section{Results}\label{sec2}

\subsection*{Knowledge-grounded discovery and training of a unified restoration architecture}

\begin{figure}[p]
\centering
\includegraphics[width=\linewidth,height=0.73\textheight,keepaspectratio]{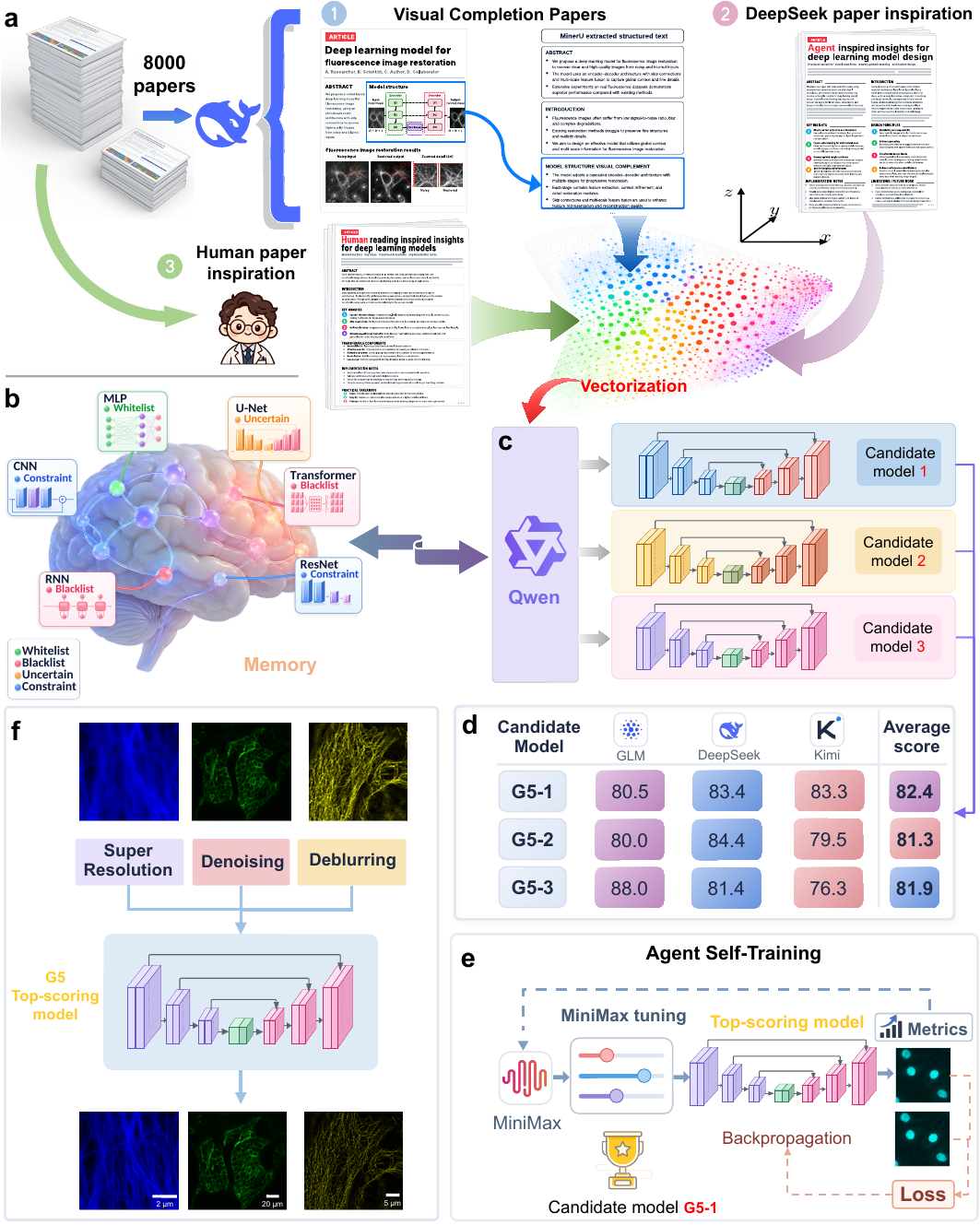}
\caption{\textbf{\textbar{} AutoFMIR autonomously designs, evaluates and trains a unified fluorescence microscopy restoration architecture.}
\textbf{a}, Three-stream domain knowledge base constructed from $\sim$8,000 papers. \textcircled{1}, MinerU extracts structured full text from PDFs, and MiniMax~M2.7 reads model-structure diagrams to backfill topological wiring, branching and feature-routing descriptions in place. \textcircled{2}, DeepSeek~V4~Pro performs goal-directed distillation of raw PDFs into transferable operators, target degradations and composition rules for fluorescence restoration. \textcircled{3}, Human experts calibrate and refine distilled insights against source papers prior to vectorization.
\textbf{b}, Offline consolidation of training records from G1--G4 into four categories of guidance for G5.
\textbf{c}, Qwen~3.7~Max generates three candidates per generation in separate sessions across G1--G5.
\textbf{d}, Three LLMs independently score each candidate before training. The mean score determines the ranking within each generation. G5-1 ranks first in G5.
\textbf{e}, MiniMax~M2.7 supervises training of all 15 candidates. G5-1 is shown as an example.
\textbf{f}, Unified cross-task deployment. The discovered G5 topology is trained with task-specific weights for BioSR SIM super-resolution (scale bar, 2~$\mu$m), FMD fluorescence denoising (20~$\mu$m) and STED optical deblurring (5~$\mu$m).}
\label{fig:autofmir_workflow}
\end{figure}

AutoFMIR is a multi-agent system that designs, evaluates and trains fluorescence restoration architectures over five generations (G1--G5) using published literature and training feedback (Fig.~\ref{fig:autofmir_workflow}). The pipeline starts with a three-stream retrieval corpus built from approximately 8,000 papers on image restoration, fluorescence microscopy and optical super-resolution (Fig.~\ref{fig:autofmir_workflow}a). Because multiscale branches, skip connections and feature-routing pathways in these papers appear primarily in schematic diagrams, we extracted structured full text with MinerU and used MiniMax~M2.7 to read each diagram and insert textual descriptions of module wiring and data flow at the original figure locations (Fig.~\ref{fig:autofmir_workflow}a, \textcircled{1}). In parallel, DeepSeek~V4~Pro read the source PDFs to distill transferable operators, target optical degradations and module composition rules linking image formation to network design (Fig.~\ref{fig:autofmir_workflow}a, \textcircled{2}). Five researchers audited and calibrated these entries against the original papers to verify their accuracy, completeness and conditions of use (Fig.~\ref{fig:autofmir_workflow}a, \textcircled{3}). We indexed the three streams together and varied which streams the generator could retrieve.

To examine how the available knowledge shaped the designs, we used Qwen~3.7~Max to generate three candidate architectures in a fresh session for each generation (Fig.~\ref{fig:autofmir_workflow}b,c). G1 provided a baseline without retrieval or training memory. G2 added retrieval from full texts enriched with diagram descriptions, G3 added DeepSeek's design principles and G4 added the expert-calibrated entries. After training all 12 candidates from G1--G4, we consolidated their training records into design guidance. G5 combined this guidance with all three literature streams.

Before each candidate was trained, GLM-5.1, DeepSeek~V4~Pro and Kimi~K2.6 independently scored its code (Fig.~\ref{fig:autofmir_workflow}d). Within G5, the three evaluators ranked G5-3, G5-2 and G5-1 first, respectively. Averaging their scores ranked G5-1 first (82.4), followed by G5-3 (81.9) and G5-2 (81.3). MiniMax~M2.7 supervised training of all 15 candidates. Extended Data Table~\ref{tab:ed_sources} lists the knowledge sources, mean panel score and highest-ranked candidate for each generation. We evaluated these five candidates on all three tasks (Extended Data Figs.~2--4). We refer to G5-1 as G5 in the benchmark comparisons and trained its weights separately for each task (Fig.~\ref{fig:autofmir_workflow}e,f).

\subsection*{Progressive retrieval, offline memory consolidation and autonomous training converge on G5}

\begin{figure}[p]
\centering
\includegraphics[width=\linewidth,height=0.695\textheight,keepaspectratio]{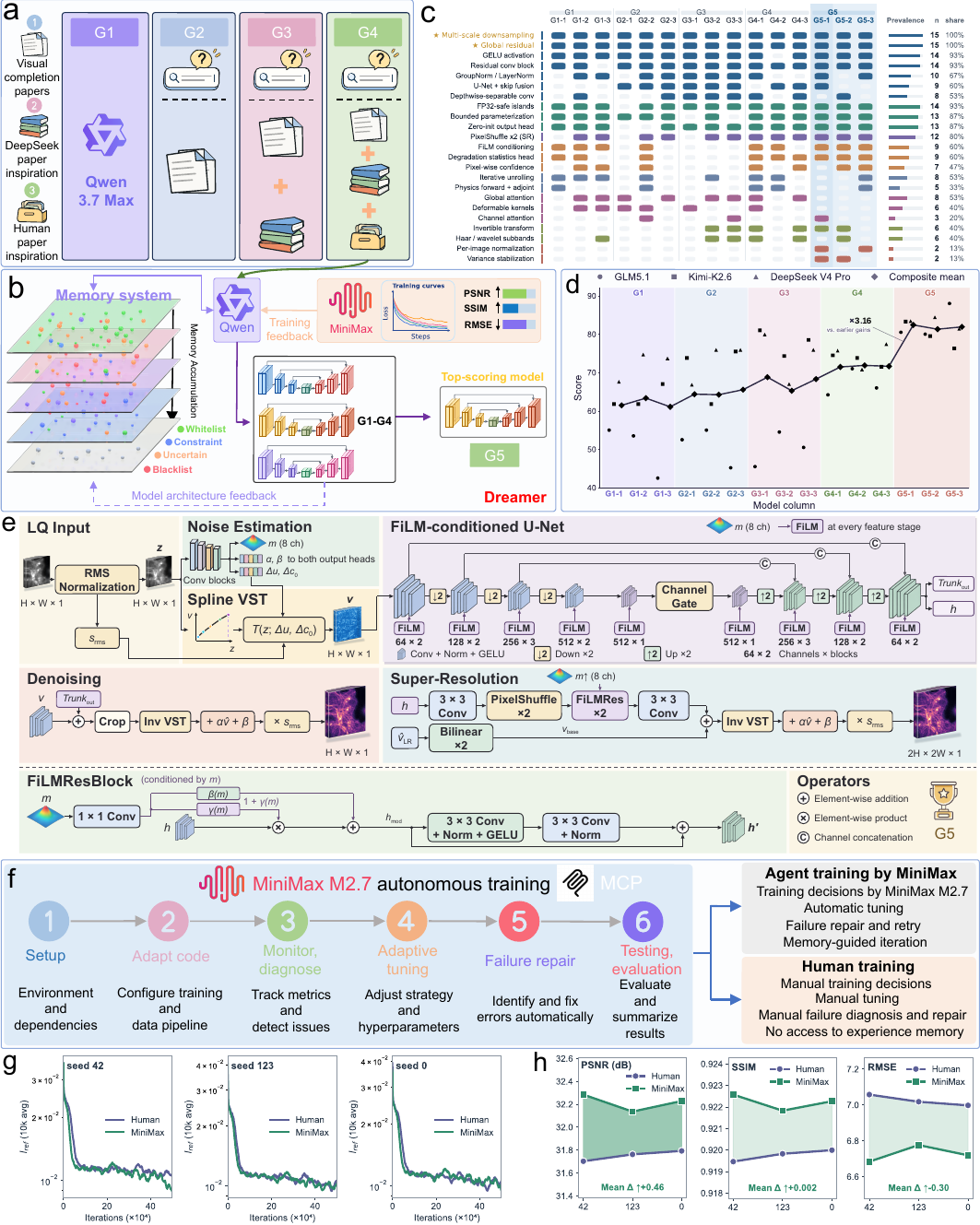}
\caption{\textbf{\textbar{} Progressive literature retrieval, dreaming-inspired memory consolidation and autonomous training converge on the physics-aware G5 architecture.}
\textbf{a}, Qwen~3.7~Max generates architectures with progressively expanded literature retrieval (Extended Data Table~\ref{tab:ed_sources}).
\textbf{b}, Training records from G1--G4 inform four categories of design guidance for G5 (\emph{Whitelist}, \emph{Blacklist}, \emph{Uncertain} and \emph{Constraint}).
\textbf{c}, Each column shows the operators present in one candidate. Bars summarize prevalence across the 15 architectures.
\textbf{d}, Individual evaluator scores and their mean for each candidate (diamonds). The mean score increased 3.16 times as much from G4 to G5 as in an average step from G1 to G4.
\textbf{e}, Schematic of the discovered G5 topology, detailing RMS normalization, the noise-estimation branch, learnable Spline VST, FiLM-conditioned U-Net (\texttt{FiLMResBlock} inset) and dual output heads for denoising and deblurring ($H \times W \times 1$) and $2\times$ super-resolution ($2H \times 2W \times 1$).
\textbf{f}, Agent and human operators both monitor training and adjust hyperparameters.
\textbf{g}, BioSR $2\times$ super-resolution trajectories from independent paired training runs across three random seeds (42, 123 and 0), shown as the 10,000-iteration moving average of the unified reference loss $L_{\mathrm{ref}}$.
\textbf{h}, Final validation metrics (PSNR, SSIM and RMSE) from these independent runs. Mean differences (MiniMax-supervised minus manual tuning) across the three seed pairs were $+0.46$~dB in PSNR, $+0.002$ in SSIM and $-0.30$ in RMSE on the 0--255 intensity scale.}
\label{fig:autofmir_g5}
\end{figure}

The mean composite score across the three candidates in each generation rose from 61.96 in G1 to 64.71 in G2, 67.46 in G3 and 71.66 in G4 as we expanded the literature available to the generator (Fig.~\ref{fig:autofmir_g5}a,d). With offline memory consolidation~\cite{yang2024replay,chang2025sleepreplay,ye2026autodreamer}, the mean reached 81.87 in G5. This 10.21-point increase was 3.16 times the mean increase per step from G1 to G4. All three evaluators assigned higher mean scores to G5 than to G4 (+15.77 for GLM-5.1, +6.43 for Kimi~K2.6 and +8.43 for DeepSeek~V4~Pro). Extended Data Table~\ref{tab:ed_changes} shows how the mean panel score and the PSNR of the selected designs changed between successive generations.

The four memory categories summarized which design choices to retain, avoid or explore further and which constraints to apply in G5 (Fig.~\ref{fig:autofmir_g5}b). To see which operations recurred and which combinations emerged in G5, we mapped 23 classes of operators across all 15 architectures (Fig.~\ref{fig:autofmir_g5}c). Multi-scale downsampling and global residual connections appeared in all 15 architectures (100\%), establishing a common spatial restoration backbone. Degradation-statistics estimation and FiLM each appeared in 9 of 15 models (60\%) and co-occurred in 8 architectures, including all three in the highest-scoring group. Per-image normalization and variance stabilization first appeared in G5, each in two of its three candidates. G5-1 was the only candidate to combine these two operations with degradation-statistics estimation and FiLM conditioning.

In G5, the estimated noise statistics guide both the intensity transform and feature modulation (Fig.~\ref{fig:autofmir_g5}e). Because shot-noise variance depends on fluorescence intensity and photon shot noise combines with detector readout noise~\cite{mandracchia2020acsn,mandracchia2023miro}, G5 first normalizes each input image by its root-mean-square intensity ($s_{\mathrm{rms}}$) and passes it to a convolutional noise-estimation branch. The branch uses the analytical composition of noise terms adopted in FM2S~\cite{liu2026fm2s}. This branch outputs calibration parameters ($\Delta u,\Delta c_0$) for a learnable monotonic spline variance-stabilizing transform (Spline VST) designed to reduce the signal dependence of noise variance. It also generates an eight-channel spatial noise embedding ($m$) and affine correction parameters ($\alpha,\beta$). Inside the multi-scale U-Net backbone, FiLM residual blocks (\texttt{FiLMResBlock}) modulate feature gain and bias at every spatial stage using $m$, adapting denoising and structural recovery to the input noise level. A $2\times$ super-resolution head sums a bilinearly upsampled base with learned high-resolution residuals predicted via PixelShuffle to recover fine structures on a denser grid for SIM, where weak high-frequency detail is susceptible to noise artifacts~\cite{smith2021sim,liu2026ssrsim}. A same-resolution residual head supports FMD denoising and, with separately trained weights, corrects blur associated with the broader effective point-spread function in simulated low-depletion-power STED imaging~\cite{yang2025rested,lukinavicius2024stedprimer,ebrahimi2023sted}. Both heads apply the inverse VST, an affine correction and multiplication by $s_{\mathrm{rms}}$ to return to the input intensity scale.

With the G5-1 architecture fixed, we compared two ways of adjusting hyperparameters during BioSR $2\times$ super-resolution training~\cite{qiao2021biosr} (Fig.~\ref{fig:autofmir_g5}f). Human operators inspected the training curves and decided when and how to intervene. MiniMax~M2.7 monitored training through the Model Context Protocol (MCP) and used successive validation results to guide adjustments. Each pair started from identical weights and initial settings and ran for 500,000 iterations (seeds 42, 123 and 0). Across all three pairs, the agent achieved lower final reference losses ($L_{\mathrm{ref}} = 0.5 L_1 + 0.5 L_2 + 0.1 L_{\mathrm{CoBi}}$) than manual tuning (0.00906 versus 0.01063, 0.01011 versus 0.01045 and 0.00952 versus 0.01056, respectively, Fig.~\ref{fig:autofmir_g5}g). Final validation PSNR was higher in all three pairs (32.28 versus 31.70, 32.14 versus 31.76 and 32.23 versus 31.79~dB, respectively). The corresponding mean improvements were $+0.46$~dB in PSNR, $+0.002$ in SSIM and $-0.30$ in RMSE on the 0--255 intensity scale (Fig.~\ref{fig:autofmir_g5}h). We next tested how well this architecture restored images across three distinct degradations when trained separately for each task (Figs.~3--5).

\subsection*{G5 improves super-resolution fidelity across subcellular structures on BioSR}

We first tested whether G5, trained with dedicated 2$\times$ super-resolution weights, recovers subcellular detail visible in structured illumination microscopy (SIM) references from diffraction-limited wide-field inputs on BioSR~\cite{qiao2021biosr} (Fig.~3). Across 351 paired validation images covering clathrin-coated pits (CCPs, $n = 86$), endoplasmic reticulum (ER, $n = 77$), F-actin ($n = 93$) and microtubules ($n = 95$), we compared G5 with DFCAN, ENLCN, Orochi and the pretrained foundation model UniFMIR~\cite{qiao2021biosr,ma2024unifmir,xia2022enlcn,dai2025orochi}. In magnified views across all four organelles, G5 resolved closely spaced F-actin filaments, intersecting microtubules, hollow CCP rings and fine openings in the ER network that closely matched the ground-truth (GT) SIM references (Fig.~3a--h). Along a line through an individual CCP ring where diffraction blur merged the wide-field input into a single broad peak ($R^2 = 0.645$), G5 recovered both ring walls and the central trough with $R^2 = 0.977$, ahead of Orochi ($0.927$), DFCAN ($0.808$), ENLCN ($0.797$) and UniFMIR ($0.667$) (Fig.~3e,f).

Line profiles from three additional filamentous and tubular fields of view show how G5 corrects two complementary diffraction-induced intensity errors in wide-field imaging: inter-filament background fill-in and high-frequency peak attenuation (Extended Data Fig.~1). In the dense F-actin meshwork, wide-field intensity in a valley between neighbouring filaments rose to approximately 121 arbitrary units, whereas G5 recovered a valley intensity of approximately 56, close to 54 in the SIM reference (Extended Data Fig.~1a,b). At a microtubule ridge, wide-field intensity fell to approximately 102 compared with 135 in the SIM reference, and G5 restored approximately 131 (Extended Data Fig.~1d,e). Across ER tubules, G5 reproduced both the reference peak of approximately 223 and the steep intensity decline beside it (Extended Data Fig.~1g,h). Evaluated across 200 corresponding positions along each marked line, G5 achieved $R^2$ values of 0.980 for F-actin, 0.987 for microtubules and 0.9996 for ER (1.000 rounded to three decimal places), exceeding the highest baseline $R^2$ on each transect (0.886, 0.849 and 0.998; Extended Data Fig.~1c,f,i).

Reference-based Fourier ring correlation (FRC) against the paired SIM references~\cite{nieuwenhuizen2013frc} quantified spatial-frequency fidelity across the full validation set (Fig.~3i--l). At the 1/7 threshold, G5 reached mean per-image cut-off frequencies of 13.63~$\mu\mathrm{m}^{-1}$ for CCPs, 7.39~$\mu\mathrm{m}^{-1}$ for ER, 7.05~$\mu\mathrm{m}^{-1}$ for F-actin and 9.46~$\mu\mathrm{m}^{-1}$ for microtubules, extending high-frequency spectral agreement with the SIM ground truth by 8.1\%, 10.0\%, 12.6\% and 16.9\% over the best baseline for each organelle. Microtubules showed the largest gain, increasing from 8.09~$\mu\mathrm{m}^{-1}$ for Orochi to 9.46~$\mu\mathrm{m}^{-1}$ for G5 (Fig.~3l).

Image-wide fidelity and local gradient metrics across all 351 validation pairs placed G5 first on every organelle (Fig.~3m,n). Pooled across the dataset, G5 achieved a mean PSNR of 32.24~dB, exceeding the strongest baseline Orochi by 3.31~dB and UniFMIR by 4.83~dB (Fig.~3m). Relative to Orochi, G5 increased mean SSIM from 0.886 to 0.922 and lowered mean RMSE from 9.78 to 6.72 on the 0--255 intensity scale. Local image-gradient evaluation yielded the lowest median gradient magnitude similarity deviation (GMSD)~\cite{xue2014gmsd} for G5 in all four structure groups (Fig.~3n).

{\interlinepenalty=10000 We evaluated the top-ranked design from each generation on the same 351 validation pairs (Extended Data Fig.~2). Mean PSNR increased from 26.91~dB in G1 to 30.26, 30.79, 31.34 and 32.24~dB in G2--G5, respectively. The largest increase (+3.35~dB) occurred when G2 introduced full-text retrieval (Extended Data Table~\ref{tab:ed_changes}). Over the same sequence, mean SSIM climbed from 0.864 to 0.907, 0.913, 0.917 and 0.922, and mean RMSE fell from 11.93 to 8.25, 7.76, 7.32 and 6.72, with consistent trends across every organelle (Extended Data Fig.~2e--h). On the representative F-actin transect, profile $R^2$ rose from 0.086 for wide-field input to 0.542, 0.859, 0.879, 0.895 and 0.899 across G1--G5 (Extended Data Fig.~2a--d). Along the single CCP ring from Fig.~3e,f, unguided G1 separated the two walls with shifted peaks ($R^2 = 0.811$), G2 produced the largest single-generation improvement ($R^2 = 0.944$), G3 and G4 refined agreement to 0.956 and 0.973, and G5 reached 0.977 (Extended Data Fig.~5a,b).\par}

\begin{figure}[p]
\centering
\includegraphics[width=\linewidth,height=0.75\textheight,keepaspectratio]{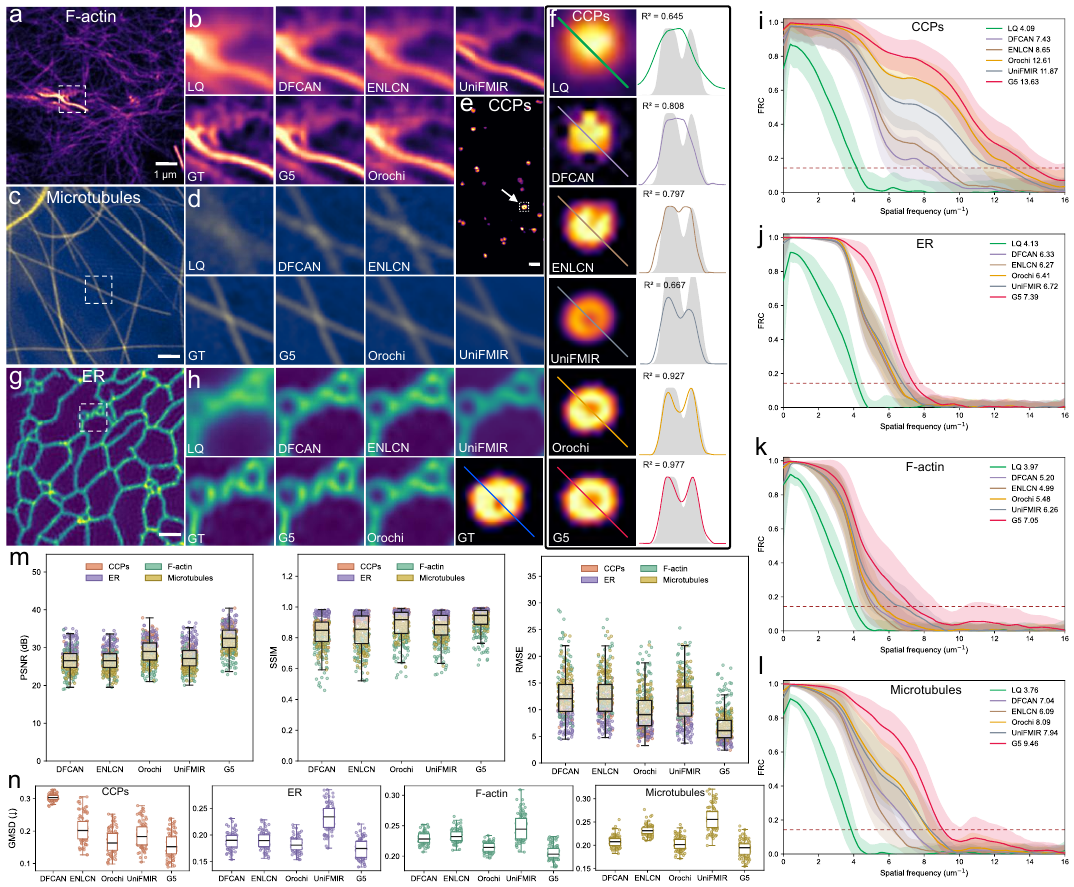}
\caption{\textbf{\textbar{} G5 achieves high-fidelity $2\times$ super-resolution across subcellular structures on the BioSR benchmark.}
\textbf{a--h}, SIM reference fields and magnified views of F-actin (\textbf{a,b}), microtubules (\textbf{c,d}), clathrin-coated pits (CCPs, \textbf{e,f}) and endoplasmic reticulum (ER, \textbf{g,h}). Dashed white boxes in \textbf{a,c,e,g} mark the regions shown for the wide-field low-quality (LQ) input, reconstructions from DFCAN, ENLCN, UniFMIR, Orochi and G5, and the ground-truth (GT) SIM reference. Scale bars, 1~$\mu$m. In \textbf{f}, coloured curves show luminance sampled along the marked lines through one CCP, with position normalized to line length. Gray shading shows the SIM profile, and labels give $R^2$ relative to that profile.
\textbf{i--l}, FRC between the wide-field input or each reconstruction and its paired SIM reference for CCPs (\textbf{i}), ER (\textbf{j}), F-actin (\textbf{k}) and microtubules (\textbf{l}). Curves show means and shading indicates one standard deviation across image pairs. Dashed lines mark the $1/7$ threshold. Legends report mean per-image cut-off frequencies ($\mu\mathrm{m}^{-1}$), with the Nyquist frequency used for curves that stayed above threshold.
\textbf{m}, PSNR, SSIM and RMSE pooled across 351 validation pairs (86 CCP, 77 ER, 93 F-actin and 95 microtubule image pairs). Each point represents one image pair, coloured by structure. Boxes span the interquartile range and central lines mark medians. RMSE is reported on the 0--255 intensity scale.
\textbf{n}, GMSD distributions for each of the four structures. Lower values indicate closer agreement with the SIM reference in local gradient magnitude.}
\label{fig:biosr_sr}
\end{figure}
\clearpage

\subsection*{The unified G5 architecture improves denoising fidelity across three fluorescence microscopy modalities}

To test whether the same AutoFMIR-discovered topology generalizes to noise suppression at the native sampling scale, we retained the G5 architecture with its same-resolution output head and trained task-specific denoising weights under agent supervision on the Fluorescence Microscopy Denoising (FMD) benchmark~\cite{zhang2019fmd}, which spans confocal, two-photon and wide-field microscopy with 50-frame averages as references (Fig.~4). We compared G5 with three human-engineered denoisers: DnCNN, DeepCAD and LFFL~\cite{li2021deepcad,zhang2017dncnn,zhang2026lffl}. In single-frame confocal images of bovine pulmonary artery endothelial (BPAE) cells, raw inputs showed strong stochastic fluctuations in dim cytoplasmic regions, with spurious spikes matching the intensity of adjacent bright structures; G5 suppressed these fluctuations while preserving the peak locations and inter-peak valleys of the 50-frame reference (Fig.~4a--c). Across two-photon and wide-field specimens, filaments crossing the profile transect tested trajectory continuity and contrast against dark backgrounds, and G5 recovered the primary filamentous structures and their profile peaks in both modalities (Fig.~4d--i). At the bright terminal region of the two-photon profile (reference peak $\sim$185 intensity units), G5 attenuated the peak to $\sim$142 units while LFFL amplified it to $\sim$227 units, showing opposing local intensity biases at this high-intensity boundary (Fig.~4e,f).

Single-cell analysis in confocal mouse tissue directly verified intracellular intensity preservation (Fig.~4j,k). Along a diagonal transect spanning a dim pre-peak shoulder, the central bright peak and a steep post-peak drop-off into background, noise in the raw input corrupted the weak shoulder and distorted the peak crest. G5 restored the shoulder, peak width and sharp boundary transition cleanly. Using the same raw input frame for all methods at this identical crop, profile $R^2$ values relative to the reference reached 0.994 for G5, ahead of DnCNN (0.988), LFFL (0.988), DeepCAD (0.969) and the raw input (0.964) (Fig.~4k).

Dataset-wide evaluations across five input noise regimes (single-frame raw inputs and 2-, 4-, 8- and 16-frame averages; 600 paired evaluation images per regime from the official FOV19 split, spanning 12 FOVs with 50 repeated captures each) placed G5 first in mean PSNR, SSIM and RMSE under every condition (Fig.~4l--n). The largest margin appeared under photon-starved single-frame inputs, where G5 reached 35.88~dB mean PSNR, exceeding the strongest baseline DeepCAD by 0.99~dB while increasing mean SSIM from 0.9101 to 0.9246 and reducing mean RMSE from 4.81 to 4.27 on the 0--255 intensity scale. Broken down by modality on single-frame inputs, G5 outperformed DeepCAD by 0.53~dB on confocal, 1.28~dB on two-photon and 1.39~dB on wide-field images. At 16-frame averaging, where all methods converged toward the reference, G5 maintained its lead at 41.83~dB PSNR compared with 41.32~dB for the strongest baseline LFFL.

{\interlinepenalty=10000 We compared the five panel-selected designs on the same FMD images at each noise level (Extended Data Figs.~3 and~6). On the single-frame confocal BPAE cell, G1 retained pronounced fluctuations in dim intracellular regions (profile $R^2 = 0.596$); G2 restored the primary dark-to-bright intensity transition ($R^2 = 0.876$), and G3, G4 and G5 refined profile agreement to 0.895, 0.914 and 0.917, respectively (Extended Data Fig.~3a--d). Across 600 single-frame images, mean PSNR rose from 33.07~dB in G1 to 35.40~dB in G2 (Extended Data Fig.~3e). From G2 to G3, the mean panel score increased by 2.75 points, yet single-frame PSNR fell by 0.48~dB to 34.92~dB (Extended Data Table~\ref{tab:ed_changes}). The same decline occurred for 2-, 4-, 8- and 16-frame averages (36.63 to 36.18, 37.86 to 37.48, 39.30 to 38.98 and 41.62 to 41.30~dB, respectively). With expert-calibrated entries, G4 recovered the loss at all five noise levels and reached 35.60~dB on single frames. G5 improved on G4 by a further 0.15--0.33~dB across the five conditions (Extended Data Fig.~3e--i). On the mouse-tissue cell from Fig.~4j evaluated on a single shared input frame at identical crop coordinates, intracellular profile $R^2$ rose monotonically from 0.930 (G1) to 0.956 (G2), 0.963 (G3), 0.977 (G4) and 0.994 (G5) (Extended Data Fig.~6a,b).\par}

\begin{figure}[p]
\centering
\includegraphics[width=\linewidth,height=0.665\textheight,keepaspectratio]{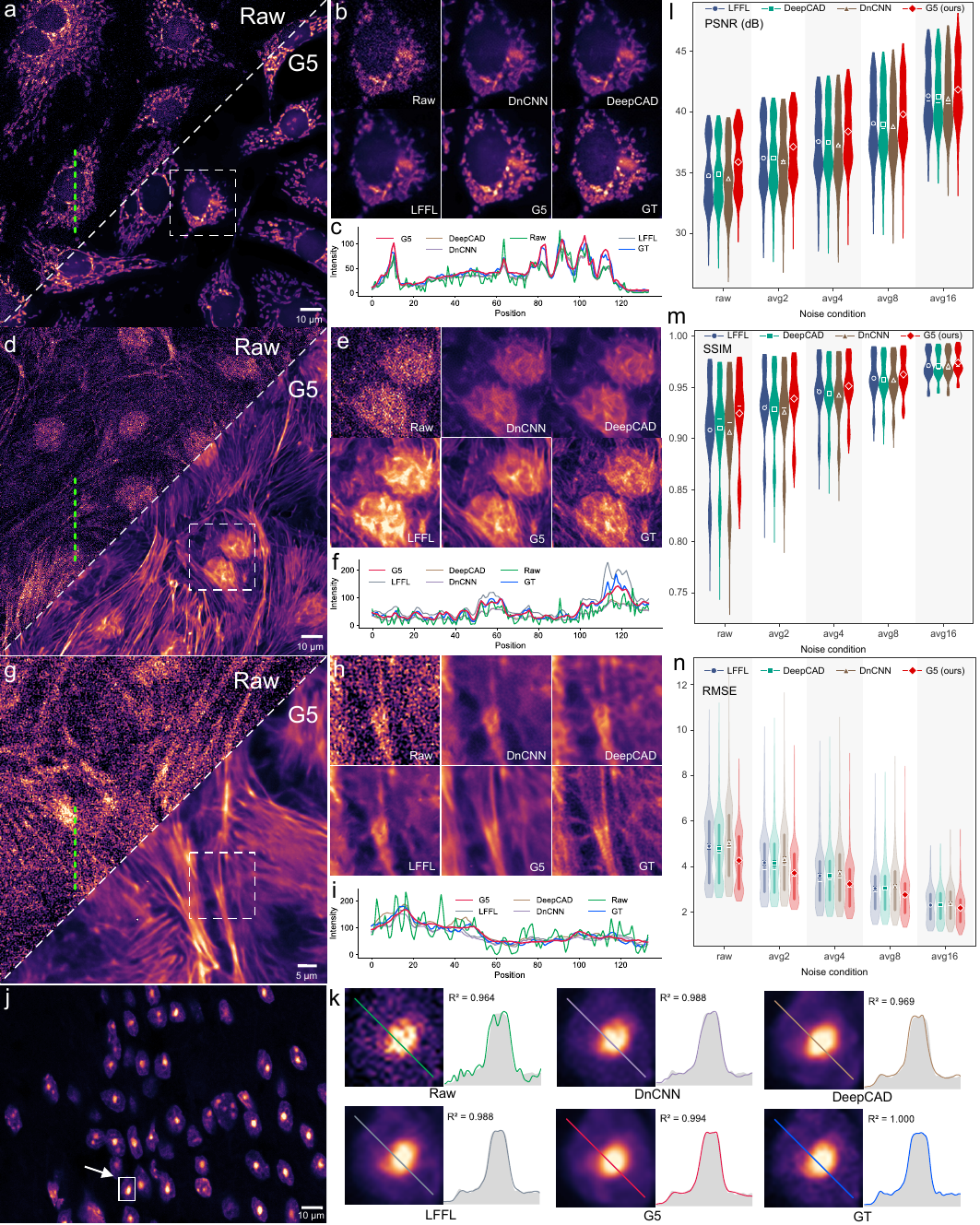}
\caption{\textbf{\textbar{} G5 improves cross-modality denoising fidelity on the FMD benchmark.}
\textbf{a--i}, Single-frame denoising of bovine pulmonary artery endothelial (BPAE) cells across confocal (\textbf{a--c}), two-photon (\textbf{d--f}) and wide-field (\textbf{g--i}) microscopy. \textbf{a,d,g}, Split-view comparisons of raw single-frame inputs and G5 outputs; dashed white boxes mark magnified regions and dashed green lines mark intensity-profile transects. Scale bars, 10~$\mu$m (\textbf{a,d}) and 5~$\mu$m (\textbf{g}). \textbf{b,e,h}, Magnified views of raw inputs, DnCNN, DeepCAD, LFFL, G5 and 50-frame average ground truth (GT). \textbf{c,f,i}, Intensity profiles along the green transects comparing recovery of local fluorescence peaks and inter-peak valleys.
\textbf{j,k}, Single-cell subcellular analysis in confocal mouse tissue. \textbf{j}, Confocal field of view with an arrow marking the selected cell and a white box indicating the magnified bright locus (scale bar, 10~$\mu$m). \textbf{k}, Magnified crops and diagonal intensity profiles spanning the dim pre-peak shoulder, central peak and steep trailing edge against GT (gray shading), with profile $R^2$ values indicated (Raw, 0.964; DeepCAD, 0.969; DnCNN, 0.988; LFFL, 0.988; G5, 0.994). Within each representative comparison in \textbf{b,e,h,k}, all denoising methods were evaluated on the same raw input frame, using identical fields of view and crop coordinates; the corresponding 50-frame average served as the ground-truth reference.
\textbf{l--n}, Frame-level PSNR (\textbf{l}), SSIM (\textbf{m}) and RMSE (\textbf{n}) across five input noise regimes (\texttt{raw} and \texttt{avg2}--\texttt{avg16}; $n = 600$ paired evaluation frames per regime from 12 FOV19 fields, 50 repeated captures per FOV) for DnCNN, DeepCAD, LFFL and G5. Violin widths show empirical densities; thick vertical bars denote interquartile ranges; white horizontal lines denote medians; symbols and error bars summarize the descriptive frame-level mean $\pm$ 1.96~s.e.m. across the 600 repeated-acquisition frames (red diamonds, G5). RMSE is reported on the 0--255 intensity scale.}
\label{fig:fmd_denoising}
\end{figure}
\clearpage

\subsection*{G5 improves simulated low-depletion-power STED deblurring across subcellular structures}

We finally tested whether the same G5 topology reverses optical blur at the native sampling scale in simulated low-depletion-power stimulated emission depletion (STED) microscopy, where reduced depletion irradiance lowers photodamage at the expense of a broader effective point-spread function~\cite{lukinavicius2024stedprimer,ebrahimi2023sted} (Fig.~5). We directly used the publicly released, pre-split STED data package from LargePNet~\cite{hou2026largepnet}, retaining its original training, validation and held-out test partitions; low-quality inputs were generated from real high-resolution STED images by Gaussian blur ($\sigma = 2.0$--$4.0$ pixels) and moderate Poisson--Gaussian noise. Using the same-resolution output head and agent-supervised task-specific weights selected strictly on the 132-image STED validation split, we benchmarked G5 against RCAN, Restormer and LargePNet~\cite{chen2021rcan,hou2026largepnet,zamir2022restormer} on 240 independent held-out test pairs spanning endoplasmic reticulum (ER, $n = 48$), microtubules (MT, $n = 144$) and mitochondrial inner membranes (MitoInner, $n = 48$). Across split-view fields, magnified regions and intensity transects for all three organelles, G5 sharpened blurred membrane boundaries and tracked ground-truth peaks and inter-peak troughs more closely than both low-quality STED inputs and competing baselines (Fig.~5a--c,e--g,i--k).

Reference-based FRC against the paired high-resolution STED ground truth across all held-out test pairs per structure (ER, $n = 48$; MT, $n = 144$; MitoInner, $n = 48$) quantified this high-frequency recovery (Fig.~5d,h,l). At the $1/7$ cut-off threshold, G5 reached 0.250~cycles/pixel on ER compared with 0.240 for LargePNet (+4.1\%), and 0.286~cycles/pixel on MT compared with 0.276 for LargePNet (+3.4\%). MitoInner exhibited the largest spatial-frequency gain, increasing from 0.330~cycles/pixel for LargePNet to 0.360 for G5 (+9.1\%), matching the sharper resolution of closely spaced mitochondrial cristae. G5 also achieved the lowest GMSD across all three organelles (0.197 for ER, 0.212 for MT and 0.225 for MitoInner), confirming stronger local gradient agreement.

Image-wide metrics across all 240 test pairs confirmed consistent gains on every structure (Fig.~5m--o). G5 reached mean PSNR values of 32.52~dB for ER, 31.00~dB for MT and 32.75~dB for MitoInner, exceeding the strongest baseline LargePNet by 0.47, 0.27 and 0.24~dB, respectively. Corresponding G5 SSIM values were 0.908, 0.846 and 0.904 versus 0.898, 0.821 and 0.889 for LargePNet, and mean RMSE on the 0--255 intensity scale fell from 6.56, 7.78 and 6.16 for LargePNet to 6.24, 7.60 and 5.99 for G5. G5 used the same architecture for all three structures.

We compared the five panel-selected architectures using the STED evaluation procedure for Extended Data Fig.~4. On the representative ER field and transect, profile $R^2$ climbed monotonically from 0.135 for the low-quality input to 0.738, 0.778, 0.792, 0.813 and 0.898 across G1--G5 (Extended Data Fig.~4a--d). Across the full test sets, mean PSNR increased from 30.21 to 31.43, 31.78, 32.01 and 32.52~dB for ER, from 29.33 to 30.28, 30.50, 30.66 and 31.00~dB for MT, and from 30.49 to 32.01, 32.42, 32.59 and 32.75~dB for MitoInner, while mean RMSE fell from 8.15 to 6.24 for ER, 9.19 to 7.60 for MT and 7.78 to 5.99 for MitoInner, accompanied by parallel gains in SSIM (Extended Data Fig.~4e--g). For all three structures, PSNR increased most from G1 to G2 (Extended Data Table~\ref{tab:ed_changes}). The same architecture thus supported super-resolution, denoising and simulated STED deblurring with task-specific weights.

\begin{figure}[p]
\centering
\includegraphics[width=\linewidth,height=0.745\textheight,keepaspectratio]{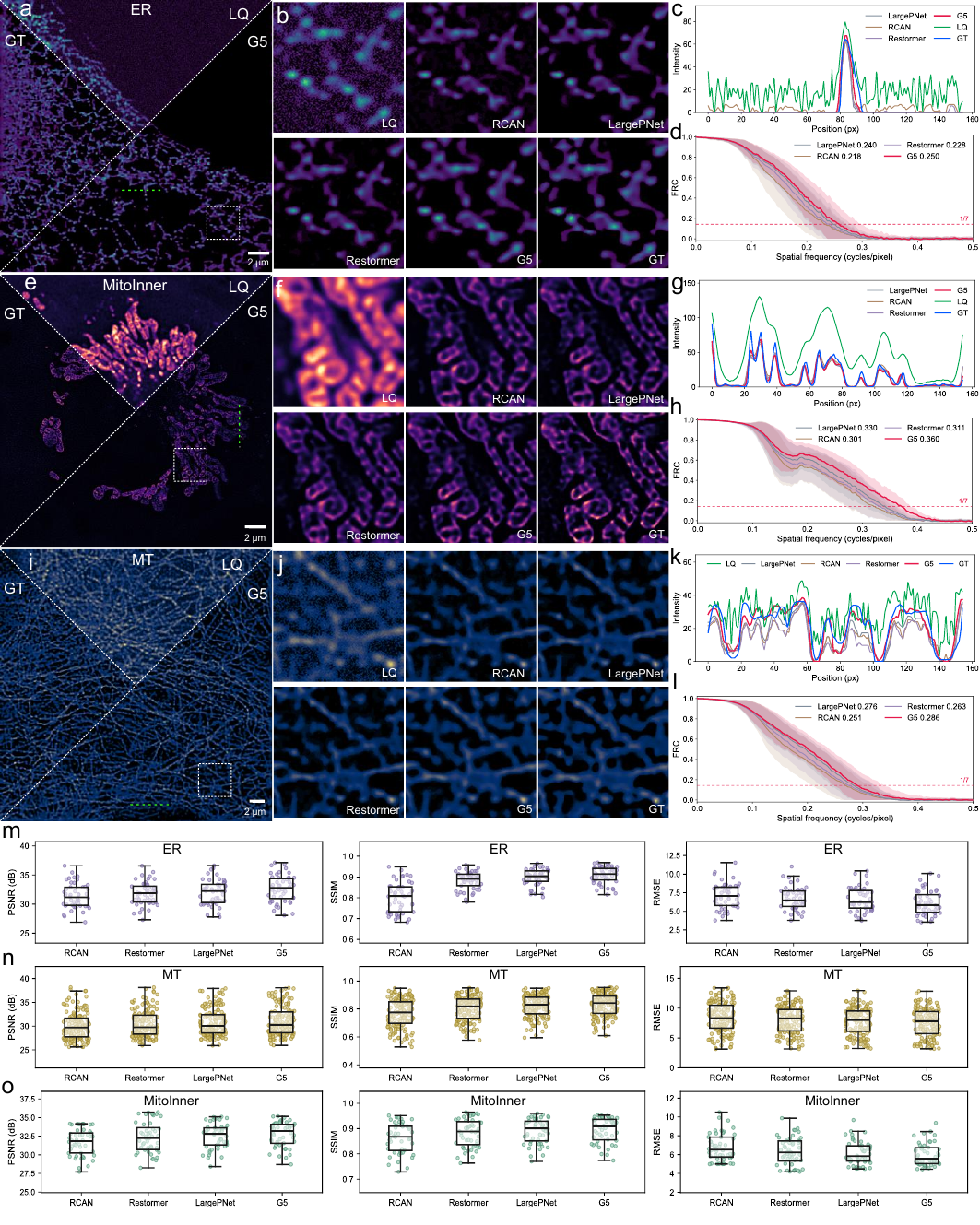}
\caption{\textbf{\textbar{} G5 improves simulated low-depletion-power STED deblurring across subcellular structures.}
\textbf{a,e,i}, Split-view STED fields comparing the low-quality (LQ) input, G5 output and ground truth (GT) for endoplasmic reticulum (ER; \textbf{a}), mitochondrial inner membranes (MitoInner; \textbf{e}) and microtubules (MT; \textbf{i}). Dashed boxes mark the magnified regions and dashed green lines mark the intensity-profile transects. Scale bars, 2~$\mu$m.
\textbf{b,f,j}, Magnified views of the LQ input, RCAN, Restormer, LargePNet and G5 reconstructions, and GT for ER (\textbf{b}), MitoInner (\textbf{f}) and MT (\textbf{j}).
\textbf{c,g,k}, Intensity profiles along the marked transects for ER (\textbf{c}), MitoInner (\textbf{g}) and MT (\textbf{k}), comparing recovery of local fluorescence peaks and inter-peak valleys.
\textbf{d,h,l}, Reference-based FRC between each reconstruction and its paired GT across all held-out test pairs for ER (\textbf{d}; $n = 48$), MitoInner (\textbf{h}; $n = 48$) and MT (\textbf{l}; $n = 144$). Curves show frequency-wise means and shading indicates one standard deviation. Dashed lines mark the $1/7$ threshold, and legends report mean per-image cut-off frequencies in $\mathrm{cycles/pixel}$.
\textbf{m--o}, Per-image PSNR, SSIM and RMSE for ER (\textbf{m}; $n=48$), MT (\textbf{n}; $n=144$) and MitoInner (\textbf{o}; $n=48$). Each point represents one test pair; boxes span the interquartile range and central lines mark medians. RMSE is reported on the 0--255 intensity scale.}
\label{fig:sted_restoration}
\end{figure}
\clearpage

\section{Discussion}\label{sec12}

AutoFMIR automates architecture discovery and supervises end-to-end training for fluorescence microscopy restoration. Combining an 8,000-paper domain corpus with offline consolidated feedback from earlier training runs, the agents converged on G5 (candidate G5-1), the only discovered architecture uniting all four physics-adaptive modules (Fig.~2c--e). G5 is a single-channel restoration network that starts with per-image root-mean-square (RMS) normalization to remove sensitivity to microscope intensity scale, followed by a convolutional noise-estimation branch extracting local and regional statistics. This branch calibrates a learnable monotonic spline variance-stabilizing transform (Spline VST) designed to reduce the dependence of noise variance on signal intensity, while producing an eight-channel spatial noise embedding that modulates every stage of a four-scale U-Net through feature-wise linear modulation (FiLM). Dual output heads complete the topology: a same-resolution residual head supports denoising and optical deblurring, and a 2$\times$ PixelShuffle head reconstructs high-frequency detail onto a finer grid, with both heads applying inverse Spline VST and rescaling back to the input intensity range (Fig.~2e). Trained separately with task-specific weights under agent supervision, G5 outperformed the evaluated specialized and pretrained baselines on BioSR super-resolution with SIM references (Fig.~3), wide-field, confocal and two-photon denoising on FMD (Fig.~4) and simulated low-depletion-power STED deblurring (Fig.~5).

Pretrained fluorescence restoration models such as UniFMIR learn shared representations across imaging conditions~\cite{ma2024unifmir}. Variation in point-spread functions, labeling densities, detector noise and photon budgets makes it difficult to assemble a corpus that adequately covers these conditions~\cite{mandracchia2023miro,guo2025deabe,lu2026fluoresfm}. On full-view BioSR super-resolution, the task-trained LargePNet outperformed fine-tuned UniFMIR~\cite{hou2026largepnet}. In our experiments, a single architecture supported three restoration tasks, with weights learned separately for each task.

Full-text retrieval in G2 coincided with the largest PSNR gains for the selected architectures on BioSR, single-frame FMD and all three STED structures. Adding training memory in G5 gave the largest increase in the mean panel score (+10.21 points) and improved PSNR in all five comparisons (Extended Data Table~\ref{tab:ed_changes}). The panel provided a common selection rule across tasks. Training revealed task-specific effects, including the lower denoising PSNR in G3 despite a higher panel score.

As training records accumulate, specific observations can become harder for an agent to retrieve from long prompts~\cite{liu2024longcontext}. AutoFMIR separated online exploration in G1--G4 from an offline step that distilled training metrics and architectural diagnostics for G5. The design draws on complementary learning systems theory~\cite{mcclelland1995cls} and work on dreaming-inspired consolidation in language agents~\cite{ye2026autodreamer,behrouz2026sleep,shinde2026scm}. Prior work has used automated feedback to guide empirical software design~\cite{aygun2026era}, structured literature knowledge to search for image classifiers~\cite{sakuma2026fairnad}, and offline consolidation to reuse experience across agent sessions~\cite{ye2026autodreamer}. G5-1 combined two operations used in earlier generations, noise estimation and FiLM, with two that emerged in G5, per-image normalization and variance stabilization (Fig.~\ref{fig:autofmir_g5}b,c).

Keeping the architecture fixed also allowed us to compare how human operators and an agent used training feedback. On BioSR, both adjusted hyperparameters during training. The agent reviewed validation metrics every 1,000 iterations and took action after three consecutive checks without improvement. Basing decisions on successive checks may help distinguish a plateau from an isolated fluctuation. Under the same 500,000-iteration budget, agent supervision improved validation PSNR in every pair, by 0.46~dB on average (Fig.~\ref{fig:autofmir_g5}f--h).

Benchmark evaluation reflects the partition structure of public fluorescence datasets. Because BioSR and FMD provide canonical two-way splits without dedicated validation subsets, training-time agent monitoring, checkpoint selection and G1--G4 record logging shared their official held-out partitions, which can introduce selection optimism in absolute benchmark scores. Pre-training static code review selected G5-1 without access to image metrics, and the three-way STED benchmark verified consistent gains on 240 held-out test images excluded from agent supervision, checkpoint selection and offline memory consolidation. Adding nested internal validation splits to two-way public benchmarks will further separate autonomous search and hyperparameter optimization from final evaluation in future runs.

We evaluated AutoFMIR on two-dimensional restoration tasks with paired low- and high-quality training images. Self-supervised objectives could extend agent-supervised training to live-cell acquisitions where paired references are unavailable~\cite{zhang2023deepsemi,qu2024sn2n,liu2026ssrsim}. Extending the retrieval corpus and search space to anisotropic volumes and time-lapse sequences would let the agents account for axial resolution and temporal dependencies. Calibrated pixel-wise uncertainty estimates could flag regions that warrant inspection before downstream biological measurements~\cite{chen2026fluogen,liu2025bayesdl,qiao2026dpa}. Similar caution is warranted for AI-driven optical reconstruction more generally, where hallucinated outputs and incomplete ground truth remain recognized concerns~\cite{pang2026deep}. The retrieval index can incorporate new findings on optical image formation and restoration independently of the LLM weights~\cite{asai2026openscholar,lewis2020rag}. More broadly, AutoFMIR establishes that literature-grounded, memory-consolidated agents can automate both physics-aware architecture discovery and task-specific training, turning months of manual bioimaging model engineering into a reproducible autonomous workflow. AutoFMIR therefore exemplifies the workflow-level integration advocated in AI for Science~\cite{xu2026ai}; its expert calibration, benchmark comparisons and archived training records provide concrete mechanisms for validation, traceability and human oversight.

\section*{Methods}

\subsection*{AutoFMIR framework and three-stream literature retrieval}
AutoFMIR was implemented as an API-driven multi-agent pipeline integrating five language models: Qwen~3.7~Max for PyTorch architecture synthesis, MiniMax~M2.7 for multimodal diagram parsing and workstation training control via the Model Context Protocol (MCP), DeepSeek~V4~Pro for restoration-oriented literature distillation, and a three-model panel (GLM-5.1, DeepSeek~V4~Pro and Kimi~K2.6) for candidate evaluation. Prompts, structured schemas and scoring rubrics are provided in the Supplementary Information. Qwen~3.7~Max generated three PyTorch candidates per generation. Each of the five generations began in a new session with no conversation history from earlier generations. All 15 candidates underwent agent-supervised training without manual code edits or hyperparameter interventions. The top-ranked G5-1 topology was instantiated separately from random initialization for BioSR super-resolution, FMD denoising and STED deblurring.

To build the retrieval corpus, we collected 10,612 publications across IEEE journals, arXiv, CVPR, NeurIPS and ICCV covering image restoration, denoising, super-resolution and fluorescence microscopy, retaining 8,000 relevant papers. Each paper was processed into three complementary streams: (1) structured full text parsed by MinerU~3.0.0 with architecture diagrams read by MiniMax~M2.7 and backfilled in place as textual descriptions of modules, branches and feature-routing pathways; (2) restoration-oriented design priors distilled by DeepSeek~V4~Pro mapping transferable operators to physical degradations and composition rules; and (3) expert-calibrated entries audited by five researchers using model- and code-assisted verification against source papers, with incomplete diagram descriptions re-parsed by MiniMax~M2.7. All streams were vectorized for retrieval-augmented generation~\cite{lewis2020rag} using dense similarity search, reranking and top-$k$ selection. G1 used neither retrieval nor training memory. G2, G3 and G4 successively added streams (1), (2) and (3), retaining the earlier streams. The generator received no feedback from earlier training runs during G1--G4. G5 retained all three streams and added the consolidated training memory (Extended Data Table~\ref{tab:ed_sources}).

\subsection*{Offline memory consolidation and candidate evaluation}
To decouple online exploration from experience distillation, the 12 candidates from G1--G4 were trained for 500,000 iterations each (random seeds 0 and 123), and their architectures, configurations, training logs, validation metrics and failure traces were archived. Candidate-level monitoring metrics archived from G1--G4 were computed on the 132-image validation split for STED and on the official held-out evaluation splits for BioSR (351 images) and FMD (FOV19), as detailed in the benchmark datasets section. Before generating G5, we consolidated these records into four categories of guidance for Qwen~3.7~Max. The \emph{Whitelist} and \emph{Blacklist} summarized design choices to favour or avoid. \emph{Uncertain} captured choices for further exploration, and \emph{Constraint} specified structural requirements (Fig.~\ref{fig:autofmir_g5}b).

Before each candidate began training, GLM-5.1, DeepSeek~V4~Pro and Kimi~K2.6 independently scored each candidate's PyTorch code in randomized order with generation labels hidden and no access to training outcomes or benchmark image metrics, using a unified rubric covering suitability for BioSR super-resolution, FMD denoising and STED deblurring. Averaging the three evaluator scores determined within-generation ranking and selected the top-scoring topology (including G5-1) purely from pre-training code inspection, prior to model training or evaluation across Extended Data Figs.~2--4. We calculated the generation mean across the three candidate scores (Extended Data Table~\ref{tab:ed_sources}). For adjacent generations, we subtracted the earlier value from the later value separately for the generation mean score and the selected candidate's mean PSNR on each benchmark (Extended Data Table~\ref{tab:ed_changes}). For architectural profiling (Fig.~2c), each implementation was annotated as a binary presence vector across 23 operator classes (counted once per model regardless of repetition) to compute motif prevalence and co-occurrence.

\subsection*{G5 network architecture}
G5-1 is a single-channel restoration network combining per-image scale normalization, explicit noise estimation, learnable variance stabilization and a FiLM-conditioned U-Net with dual output heads (Fig.~2e). Given an input image $x$, G5 first computes a per-image root-mean-square scale:
\begin{equation}
s_{\mathrm{rms}} = \sqrt{\langle x^2 \rangle + 10^{-6}}, \qquad z = x / s_{\mathrm{rms}}.
\end{equation}
A noise-statistics branch aggregates local means and standard deviations over $3 \times 3$, $9 \times 9$ and $25 \times 25$ windows alongside $16 \times 16$ regional statistics, processed by three 40-channel convolutional layers (8-group GroupNorm and GELU). Adapting the signal-dependent noise decomposition of FM2S~\cite{liu2026fm2s}, the branch models local noise variance from local mean $M$, estimated signal $s_{\mathrm{est}}$ and predicted coefficients $k_g$ and $k_p$ as
\begin{equation}
\widehat{\sigma}^2 = (k_g M)^2 + \frac{M s_{\mathrm{est}}}{k_p},
\end{equation}
and outputs an eight-channel spatial noise embedding $m$, spline calibration parameters $(\Delta u, \Delta c_0)$ and affine rescaling parameters $(\alpha, \beta)$.

The normalized input $z$ enters a continuous 64-segment piecewise-linear spline variance-stabilizing transform (Spline VST) adapted from Noise2VST~\cite{herbreteau2024noise2vst} on $[-0.25, 3.0]$. Softplus-parameterized slopes preserve monotonicity, image-specific adjustments $(\Delta u, \Delta c_0)$ adapt slopes and offsets per input, and initialization approximates the generalized Anscombe transform $g(z) = (2/a)\sqrt{az + 3a^2/8 + b}$ ($a = 1$, $b = 1/16$), with an exact algebraic inverse sharing the same slope and offset tables in 32-bit floating point.

Stabilized features are processed by a four-stage FiLM-conditioned U-Net (channel widths 64, 128, 256 and 512 with 2, 2, 3 and 2 residual blocks; stride-2 downsampling and nearest-neighbour upsampling with skip fusion). Each FiLM residual block uses a $1 \times 1$ convolution on $m$ to modulate feature gain and bias (8-group GroupNorm and GELU), and the bottleneck pairs two FiLM blocks around a channel gate. For FMD denoising and STED deblurring, a same-resolution residual head outputs at the input grid; for BioSR 2$\times$ super-resolution, a 96-channel upsampling head combines a bilinearly upsampled base with two high-resolution residual blocks and PixelShuffle upsampling. Both heads finish with inverse Spline VST, affine correction $(\alpha, \beta)$ and multiplication by $s_{\mathrm{rms}}$.

\subsection*{Autonomous training protocol and paired optimization benchmark}
In agent-supervised runs, MiniMax~M2.7 used MCP to configure the training environment, launch jobs, monitor loss and validation metrics and recover from failures. Three consecutive validation checks without improvement triggered an autonomous policy action (learning-rate adjustment, checkpoint restoration, early stopping or failure repair). All models shared a common initial optimization recipe on single GPUs: Adam ($\text{initial lr} = 10^{-4}$, weight decay $0$, $\beta = (0.9, 0.999)$), 5,000-iteration warm-up, cosine-annealing restarts ($\eta_{\max} = [10^{-4}, 2 \times 10^{-5}]$, $\eta_{\min} = [10^{-5}, 10^{-7}]$), exponential moving average (decay $0.999$), validation every 1,000 iterations, checkpointing every 5,000 iterations and a 500,000-iteration budget.

For the BioSR comparison (Fig.~\ref{fig:autofmir_g5}f--h), we paired agent and manual training runs by random seed (42, 123 and 0). Within each pair, both runs used G5-1, the same data split and identical NVIDIA RTX~4090 GPUs. They started with identical weights, learning-rate schedules and batch sizes. In the manual condition, human operators reviewed training and validation curves and chose the timing and nature of hyperparameter adjustments. In the agent condition, MiniMax~M2.7 followed the monitoring and intervention policy described above. Both conditions were compared over 500,000 iterations under a unified reference loss, $L_{\mathrm{ref}} = 0.5 L_1 + 0.5 L_2 + 0.1 L_{\mathrm{CoBi}}$, plotted as 10,000-iteration moving averages alongside final validation PSNR, SSIM and RMSE summarized as arithmetic means of seed-level paired differences.

\subsection*{Benchmark datasets, task-specific training and baselines}
All three benchmarks used fixed data splits, unified intensity scaling and identical evaluation routines across G5, G1--G4 and all cited baseline implementations. Following published protocols for open-source fluorescence benchmarks~\cite{qiao2021biosr,ma2024unifmir,hou2026largepnet,zhang2019fmd}, BioSR and FMD retained their standard two-way partitions (training versus held-out benchmark evaluation set) for direct comparability with prior methods, whereas the STED benchmark used a three-way partition (training, validation and held-out test) isolating the test images from model selection, agent supervision and offline memory consolidation.

\textbf{BioSR super-resolution.} BioSR pairs diffraction-limited wide-field inputs with SIM references~\cite{qiao2021biosr}. Training used 77,332 patch pairs ($128 \times 128$ to $256 \times 256$ pixels: 18,585 CCP, 19,484 ER, 19,469 F-actin and 19,794 microtubule pairs), and 351 full-field images (86 CCP, 77 ER, 93 F-actin and 95 microtubule pairs) served as the held-out evaluation split excluded from gradient updates. Because BioSR provides a canonical two-way split without a separate validation subset, checkpoint selection, agent-guided hyperparameter adjustments, G1--G4 record logging and final benchmark reporting used this 351-image validation split, under identical partitions for the paired human-versus-agent comparison (Fig.~\ref{fig:autofmir_g5}f--h). G5 was trained with batch size 4 using the 2$\times$ head and $L_{\mathrm{BioSR}} = 0.5 L_1 + 0.5 L_2 + 0.05 L_{\mathrm{CoBi}}$, where $L_{\mathrm{CoBi}}$ computes contextual bilateral matching over detached VGG-19 layer 5-4 features~\cite{zhang2019zoom,ma2024unifmir} ($d_{ij} = 1 - \cos(p_i, q_j) + 0.1 \|r_i - r_j\|_2$). Baselines were DFCAN, ENLCN, Orochi and UniFMIR~\cite{qiao2021biosr,ma2024unifmir,xia2022enlcn,dai2025orochi}.

\textbf{FMD denoising.} FMD spans confocal, two-photon and wide-field microscopy across 12 sample types (240 fields of view, 50 noisy captures and one 50-frame average GT per FOV)~\cite{zhang2019fmd}. Following the official benchmark split, training used 228 FOVs ($256 \times 256$ crops), and FOV19 from each of the 12 sample types (12 FOVs; 50 repeated captures per FOV yielding 600 paired evaluation images per noise level across \texttt{raw}, \texttt{avg2}, \texttt{avg4}, \texttt{avg8} and \texttt{avg16}, totaling 3,000 pairs per model) formed the held-out evaluation partition excluded from gradient updates. Because FMD defines a two-way split without a separate canonical validation subset, FOV19 served both for training-time validation monitoring (checkpoint selection, agent policy triggers and G1--G4 record logging, configured as \texttt{test\_fov: 19}) and for final benchmark reporting. G5 was trained with batch size 4 using the same-resolution head and PSNRLoss, $L_{\mathrm{FMD}} = 40 + (10/\ln 10)\ln(\mathrm{MSE}(\widehat{y}, y) + 10^{-8})$. Baselines were DnCNN, DeepCAD and LFFL~\cite{li2021deepcad,zhang2017dncnn,zhang2026lffl}.

\textbf{Simulated low-depletion-power STED deblurring.} We directly adopted the publicly released, pre-split STED data package from LargePNet~\cite{hou2026largepnet}. Its three-way split comprised ER (288 train, 48 validation, 48 test pairs at $1024 \times 1024$), MT (144 train, 36 validation, 144 test pairs at $2048 \times 2048$) and MitoInner (288 train, 48 validation, 48 test pairs at $1024 \times 1024$), totaling 720 training, 132 validation and 240 held-out test pairs. All agent monitoring, hyperparameter adjustments, checkpoint selection and G1--G4 training records on STED used exclusively the 132-image validation split, reserving the 240 test pairs solely for final evaluation. To simulate the broader effective point-spread function of low-depletion-power STED imaging, low-quality inputs were generated from real high-resolution STED images by Gaussian blur ($\sigma = 2.0$--$4.0$ pixels) and moderate Poisson--Gaussian noise, following LargePNet~\cite{hou2026largepnet}. G5 was trained with batch size 1 using the same-resolution head and $L_{\mathrm{STED}} = L_1 + \lambda L_{\mathrm{LFFL}}$ ($\lambda = 4.76$), where the log focal frequency loss~\cite{zhang2026lffl} ($\alpha = 2$, zero-DC orthonormal Fourier transform) was evaluated on VGG-19 \texttt{conv1\_2} features. Baselines were RCAN, Restormer and LargePNet~\cite{chen2021rcan,hou2026largepnet,zamir2022restormer}.

\subsection*{Evaluation metrics, statistics and computing environment}
PSNR, single-scale SSIM, RMSE (reported in grey levels on the 0--255 scale) and Sobel-based gradient magnitude similarity deviation (GMSD; $C = 10^{-4}$)~\cite{xue2014gmsd} were computed per image pair prior to aggregation. Reference-based Fourier ring correlation (FRC)~\cite{nieuwenhuizen2013frc} was computed between each restoration output (or degraded input) and its paired ground-truth reference to quantify spatial-frequency fidelity and phase-consistent structural recovery rather than unreferenced single-image sharpness. For each image pair, an 8-pixel border was removed, the image mean was subtracted and a 2D Hann window was applied before radial Fourier-ring averaging; each curve was smoothed with a five-point moving average, and its cut-off frequency was determined by linear interpolation at the $1/7$ correlation threshold (capped at the Nyquist frequency for curves remaining above $1/7$). Summary curves display frequency-wise means ($\pm$ 1~s.d.) across images, whereas reported cut-off values denote arithmetic means of per-image cut-off frequencies, with relative percentage gains computed from unrounded means. BioSR spatial frequencies are reported in physical units ($\mu\mathrm{m}^{-1}$) using the uniform SIM reference pixel size ($0.0313~\mu\mathrm{m}$). Because acquisition pixel sizes vary across specimens in the public STED dataset (25--55~nm)~\cite{hou2026largepnet}, STED FRC was evaluated across all held-out test pairs per structure (ER, $n = 48$; MT, $n = 144$; MitoInner, $n = 48$) in normalized discrete spatial frequency ($\mathrm{cycles/pixel}$, Nyquist $= 0.5$). Intensity profiles were extracted along identical coordinates across methods (400 samples for CCPs; 200 samples over a 3-pixel band for additional BioSR transects), and profile agreement was quantified via the coefficient of determination $R^2 = 1 - \sum_i (\widehat{y}_i - y_i)^2 / \sum_i (y_i - \bar{y})^2$.

All distributional plots retain individual image observations; box plots show medians and interquartile ranges, violin plots show empirical densities, and FRC shading shows one standard deviation. On FMD, each of the 12 FOV19 sample types comprises 50 repeated acquisitions of the same specimen field ($n = 600$ frames per noise regime). FMD summary markers therefore report descriptive frame-level means ($\pm$ 1.96~s.e.m.) alongside modality-stratified means (confocal, two-photon and wide-field), without treating repeated captures within a field of view as independent replicates for inferential hypothesis testing. All experiments ran in Python~3.10, PyTorch~2.4.1 and CUDA~12.4 on single NVIDIA RTX~4090, RTX~A5000 or RTX~5880 GPUs. No new experiments involving human participants, human tissue or live animals were performed.

\section*{Data availability}

The BioSR dataset is publicly available via figshare at \url{https://figshare.com/articles/dataset/BioSR/13264793}. The FMD dataset is publicly available via Google Drive at \url{https://drive.google.com/drive/folders/1aygMzSDdoq63IqSk-ly8cMq0_owup8UM}. The STED dataset is publicly available via Zenodo at \url{https://zenodo.org/records/15694668}. A subset of the trained model weights is publicly available via Zenodo at \url{https://zenodo.org/records/24580988}; the remaining trained weights will be released upon publication.

\section*{Code availability}

The PyTorch implementations of all 15 agent-designed candidate architectures (G1--G5), the complete agent-supervised training framework and all task-specific loss functions are publicly available on GitHub at \url{https://github.com/zalbert-op/AutoFMIR}.

\begingroup
\catcode`\_=\active
\def_{\textunderscore}
\bibliography{sn-bibliography}
\endgroup

\section*{Funding}

X.R.Z., J.R.D., Z.K.X., S.Y.Z., P.F.L. and Y.D. acknowledge support from the Central Government Funds for Guiding Local Science and Technology Development (2026ZY01054), the Hangzhou Leading Innovation and Entrepreneurship Teams (TD2025003), the Hangzhou Joint Fund of the Zhejiang Provincial Natural Science Foundation of China (LHZY24F030002), the Natural Science Foundation of Hangzhou (2025SZRJJ1384) and the Hangzhou Institute for Advanced Study, UCAS. H.F.H. and P.X.L. acknowledge support from the National Natural Science Foundation of China (82330061, 2025DNJP0212), the Hong Kong Research Grant Council (15125724, 15230026), and the Hong Kong Innovation and Technology Commission (MHP/206/24, GHP/271/25SZ).

\section*{Author contributions}

X.R.Z. designed the agent framework and performed the model training. H.F.H. performed data cleaning, calibration and curation, and analysed the results. M.H.L. guided the design of the agent framework and the data cleaning and curation. Y.R.Z., J.R.D., Z.K.X., S.Y.Z. and P.F.L. performed data acquisition, cleaning, calibration and curation. Y.Z.C., F.Y. and Y.D. analysed the results. X.R.Z. drafted the initial manuscript. Y.D. and P.X.L. supervised the research and finalized the manuscript with contributions from all authors.

\section*{Competing interests}

The authors declare no competing interests.

\clearpage
\begingroup
\makeatletter
\let\c@figure\c@extendeddatafigure
\makeatother
\renewcommand{\figurename}{Extended Data Fig.}
\renewcommand{\thefigure}{\arabic{extendeddatafigure}}
\renewcommand{\theHfigure}{extended.\arabic{extendeddatafigure}}

\setcounter{extendeddatafigure}{0}
\begin{figure}[p]
\centering
\includegraphics[width=\linewidth,height=0.85\textheight,keepaspectratio]{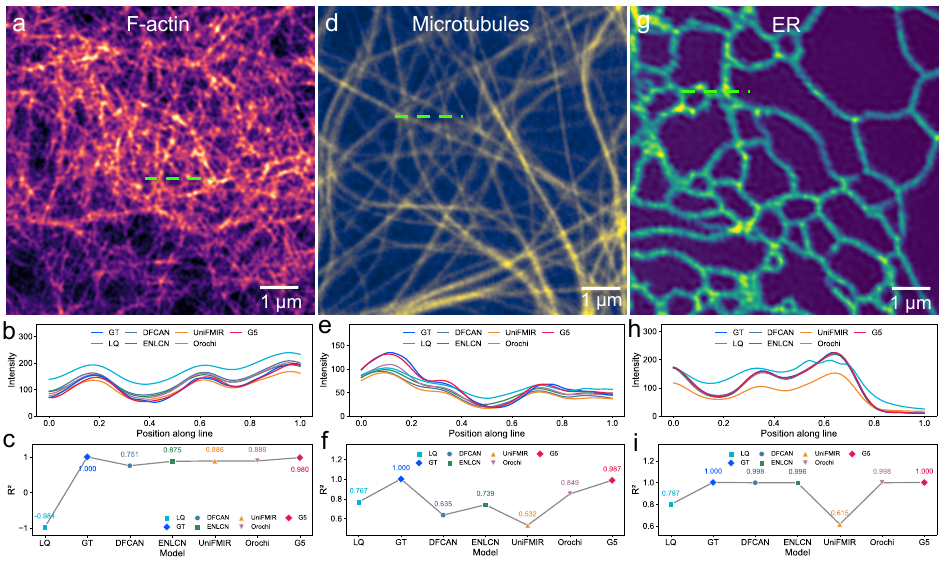}
\caption{\textbf{\textbar{} Structure-resolved intensity profiles for BioSR $2\times$ super-resolution.}
\textbf{a,d,g}, Representative reference fields of view for F-actin (\textbf{a}), microtubules (\textbf{d}) and endoplasmic reticulum (ER; \textbf{g}). Green dashed lines mark the intensity-profile transects; scale bars, 1~$\mu$m.
\textbf{b,e,h}, Intensity profiles sampled at 200 corresponding positions along the marked transects for F-actin (\textbf{b}), microtubules (\textbf{e}) and ER (\textbf{h}). Blue curves show the GT profile and coloured lines show the LQ input or reconstructions.
\textbf{c,f,i}, Coefficients of determination ($R^2$) between each intensity profile and the paired GT profile for F-actin (\textbf{c}), microtubules (\textbf{f}) and ER (\textbf{i}). G5 achieved $R^2$ values of 0.980, 0.987 and 0.9996, respectively (1.000 for ER when rounded to three decimal places); the highest baseline values were 0.886, 0.849 and 0.998.}
\label{fig:ed_biosr_profiles}
\end{figure}

\setcounter{extendeddatafigure}{1}
\begin{figure}[p]
\centering
\includegraphics[width=\linewidth,height=0.85\textheight,keepaspectratio]{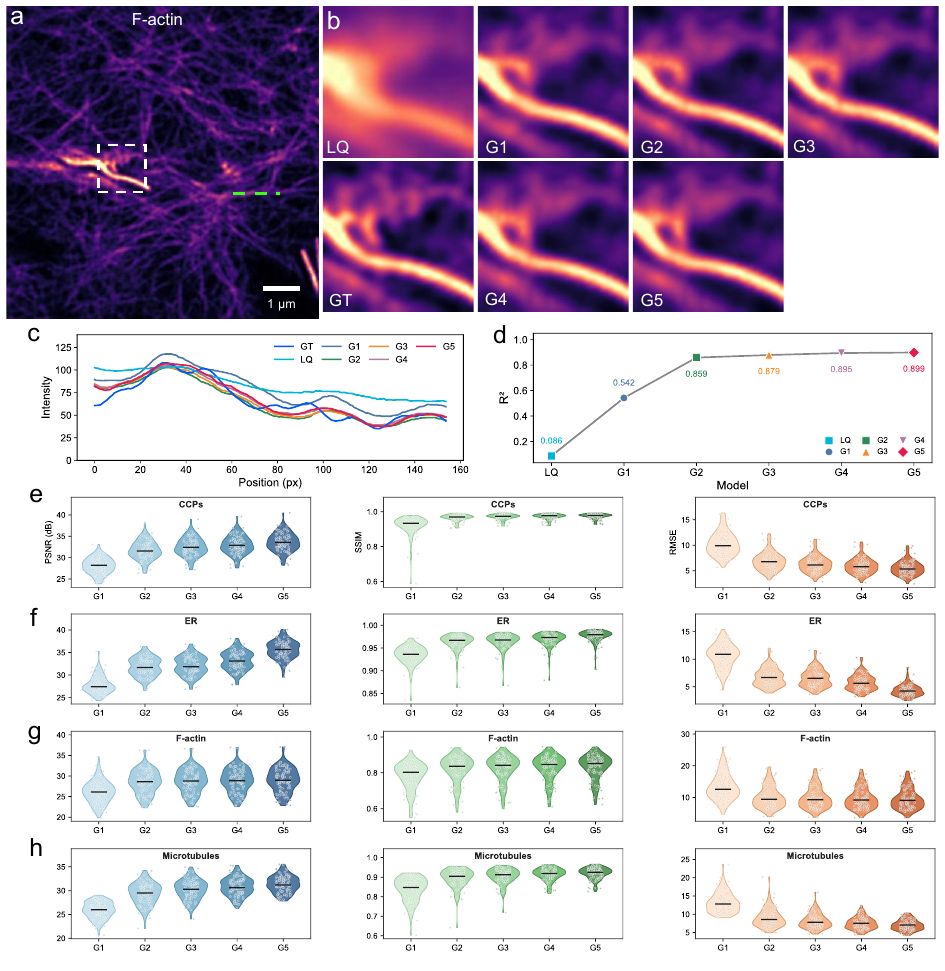}
\caption{\textbf{\textbar{} Generational evolution of BioSR $2\times$ super-resolution across G1--G5.}
Each generation is represented by its highest-ranked candidate (Extended Data Table~\ref{tab:ed_sources}).
\textbf{a}, Representative F-actin field. The dashed white box marks the magnified region in \textbf{b} and the dashed green line marks the intensity-profile transect; scale bar, 1~$\mu$m. G1 uses unguided model synthesis; G2--G4 sequentially incorporate visual-completion papers, task-directed literature distillations and human-calibrated priors; G5 adds offline consolidated training memory.
\textbf{b}, Magnified views of the wide-field low-quality (LQ) input, G1--G5 outputs and the ground-truth (GT) SIM reference.
\textbf{c}, Intensity profiles along the marked transect, comparing LQ and G1--G5 outputs with GT.
\textbf{d}, Profile $R^2$ values relative to GT: 0.086 for LQ and 0.542, 0.859, 0.879, 0.895 and 0.899 for G1--G5, respectively.
\textbf{e--h}, Dataset-wide PSNR, SSIM and RMSE (left to right) across G1--G5 for clathrin-coated pits (CCPs, \textbf{e}; $n=86$), ER (\textbf{f}; $n=77$), F-actin (\textbf{g}; $n=93$) and microtubules (\textbf{h}; $n=95$). Each point represents one validation pair; violin widths show density distributions and central marks indicate medians. RMSE is reported on the 0--255 intensity scale.}
\label{fig:ed_biosr_generations}
\end{figure}

\setcounter{extendeddatafigure}{2}
\begin{figure}[p]
\centering
\includegraphics[width=\linewidth,height=0.71\textheight,keepaspectratio]{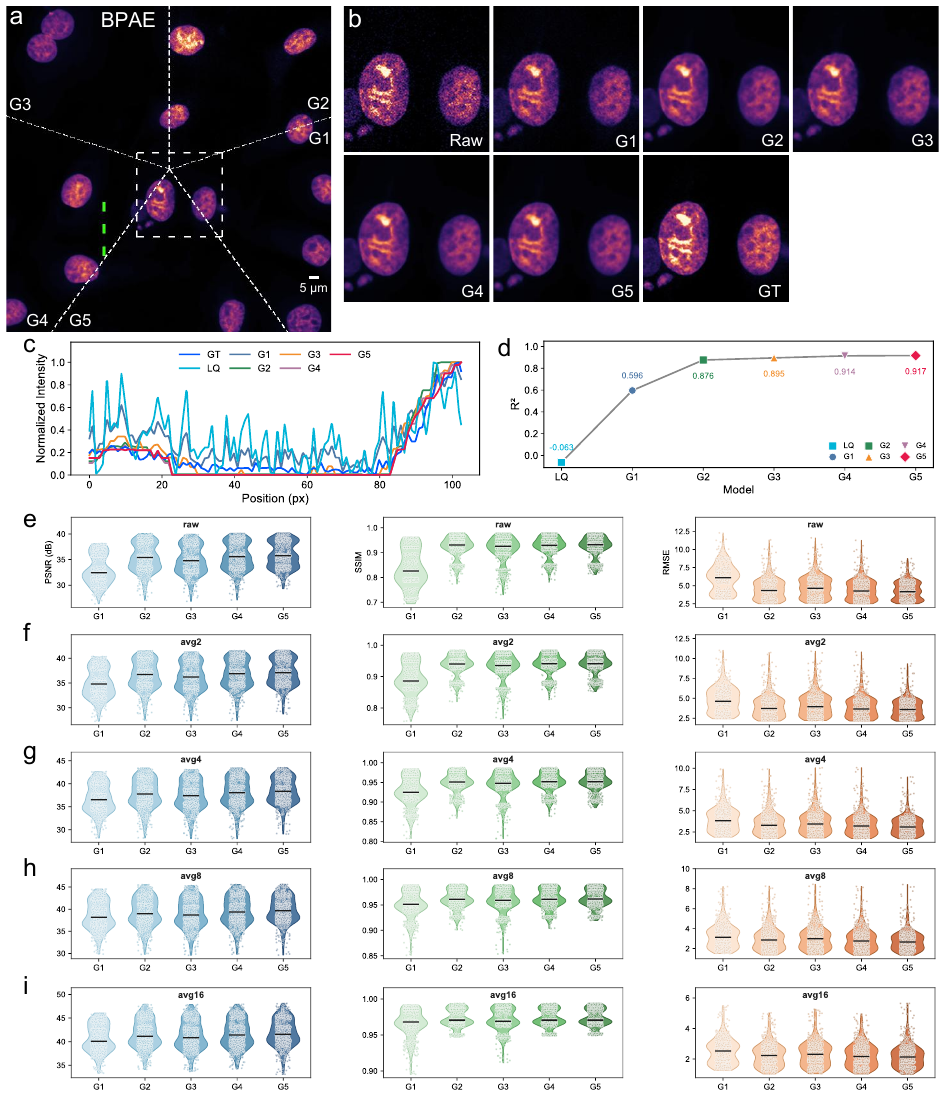}
\caption{\textbf{\textbar{} Generational evolution of denoising performance across G1--G5 on FMD.}
Each generation is represented by its highest-ranked candidate (Extended Data Table~\ref{tab:ed_sources}).
\textbf{a,b}, Single-frame confocal BPAE cell denoising across G1--G5. \textbf{a}, Five-sector composite comparing G1--G5 outputs on the identical input frame; dashed white box marks the magnified region in \textbf{b} and dashed green line marks the transect in \textbf{c} (scale bar, 5~$\mu$m). \textbf{b}, Magnified views of the raw input, G1--G5 outputs and 50-frame GT comparing suppression of granular noise and preservation of weak surrounding fluorescence.
\textbf{c,d}, Normalized intensity profiles along the green transect in \textbf{a} (\textbf{c}) and corresponding profile $R^2$ values relative to GT (\textbf{d}): raw input ($-$0.063) and G1--G5 (0.596, 0.876, 0.895, 0.914 and 0.917), with the largest single-generation jump occurring at G2 upon introducing multimodal literature retrieval.
\textbf{e--i}, Dataset-wide PSNR, SSIM and RMSE (left to right) across G1--G5 for \texttt{raw} (\textbf{e}), \texttt{avg2} (\textbf{f}), \texttt{avg4} (\textbf{g}), \texttt{avg8} (\textbf{h}) and \texttt{avg16} (\textbf{i}) inputs ($n = 600$ identical evaluation images per regime from the 12 FOV19 fields, 50 repeated captures per FOV). Points represent individual images; violin widths denote distribution density; black horizontal bars indicate medians. RMSE is reported on the 0--255 intensity scale.}
\label{fig:ed_fmd_generations}
\end{figure}

\setcounter{extendeddatafigure}{3}
\begin{figure}[p]
\centering
\includegraphics[width=\linewidth,height=0.85\textheight,keepaspectratio]{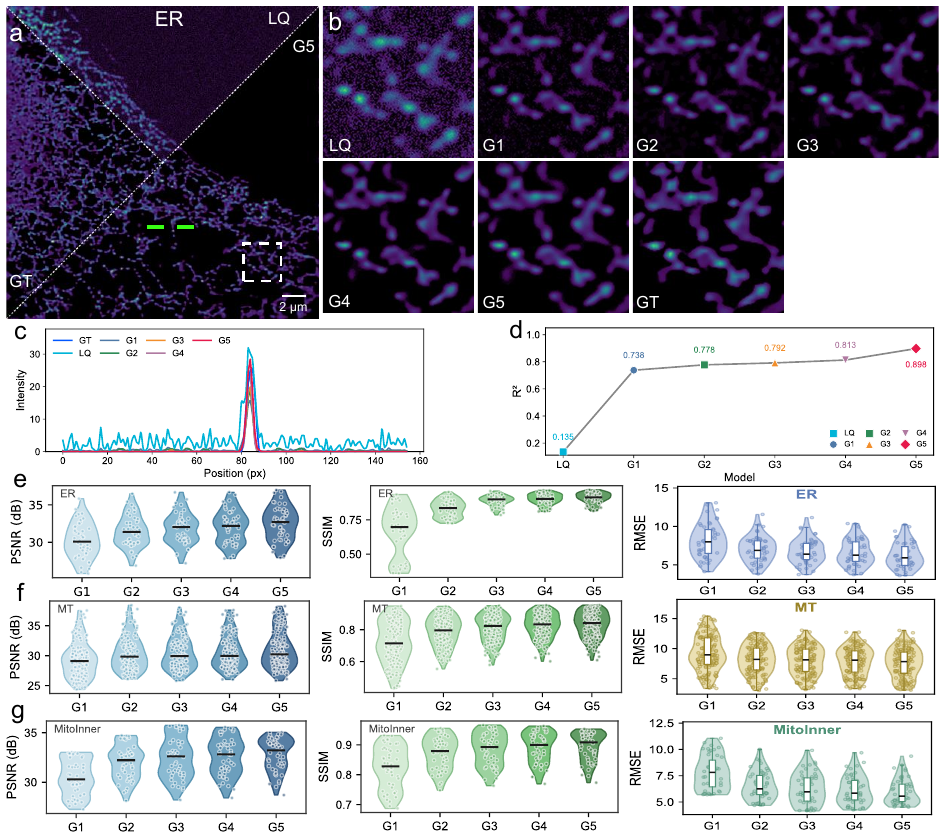}
\caption{\textbf{\textbar{} Generational evolution of simulated low-depletion-power STED restoration across G1--G5.}
Each generation is represented by its highest-ranked candidate (Extended Data Table~\ref{tab:ed_sources}).
\textbf{a}, Representative endoplasmic reticulum (ER) field showing the low-quality (LQ) input, the G5 output and ground truth (GT). Dashed boxes mark the magnified regions and the coloured line marks the intensity-profile transect; scale bar, 2~$\mu$m.
\textbf{b}, Magnified views of the LQ input, G1--G5 outputs and GT for the marked ER region.
\textbf{c}, Intensity profiles along the marked ER transect, with gray shading showing GT and coloured lines showing LQ or G1--G5 outputs.
\textbf{d}, Profile $R^2$ values relative to GT: 0.135 for LQ and 0.738, 0.778, 0.792, 0.813 and 0.898 for G1--G5, respectively.
\textbf{e--g}, Dataset-wide PSNR, SSIM and RMSE (left to right) across G1--G5 for ER (\textbf{e}; $n=48$), microtubules (MT, \textbf{f}; $n=144$) and mitochondrial inner membranes (MitoInner, \textbf{g}; $n=48$). Each point represents one test pair; violin widths show density distributions and central marks indicate medians. RMSE is reported on the 0--255 intensity scale.}
\label{fig:ed_sted_generations}
\end{figure}

\setcounter{extendeddatafigure}{4}
\begin{figure}[p]
\centering
\includegraphics[width=\linewidth,height=0.85\textheight,keepaspectratio]{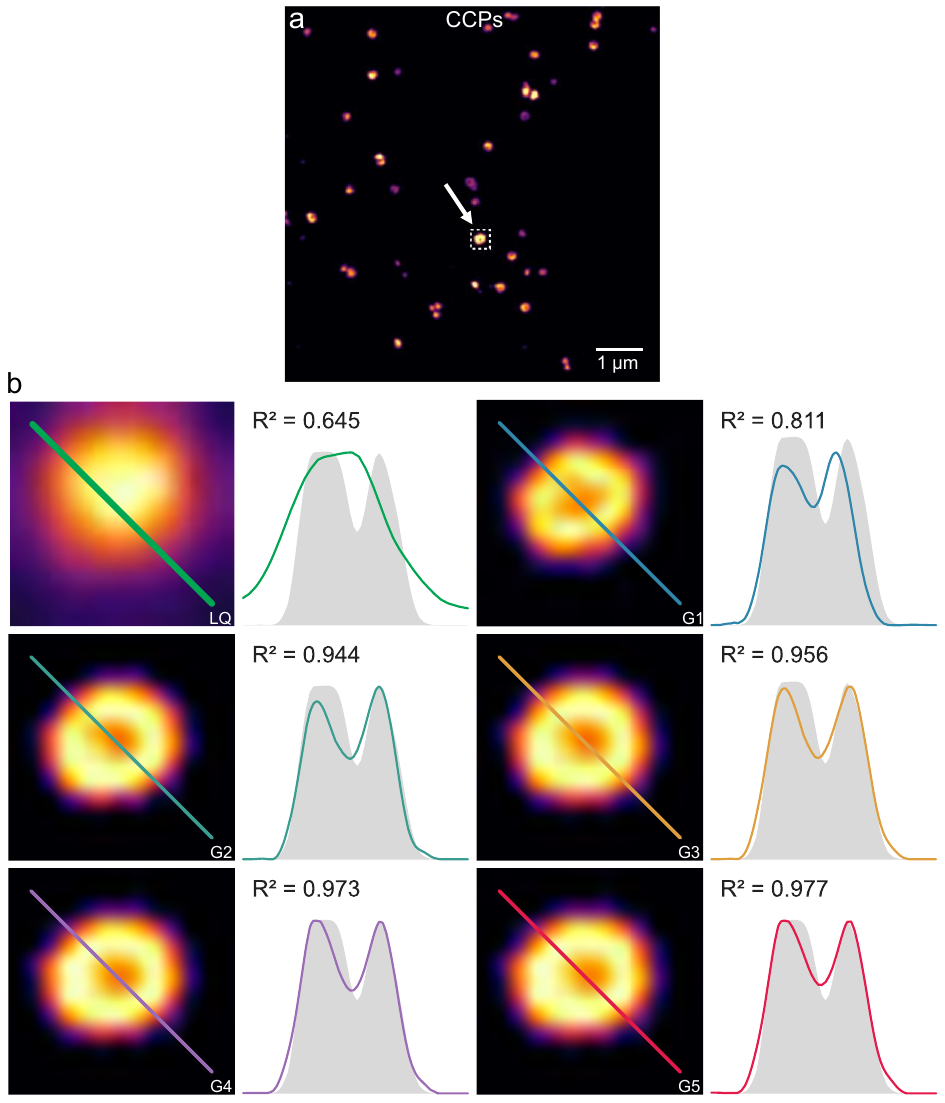}
\caption{\textbf{\textbar{} Generational recovery of a clathrin-coated pit on BioSR.}
\textbf{a}, Representative clathrin-coated pit (CCP) field of view. The white arrow and box indicate the CCP analyzed in \textbf{b}. Scale bar, 1~$\mu$m.
\textbf{b}, Magnified views of the selected CCP in the low-quality (LQ) input and G1--G5 reconstructions, together with intensity profiles extracted along the colored lines. Gray shading denotes the ground-truth (GT) SIM profile. Profile agreement with GT was quantified by $R^2$, with values of 0.645 for LQ and 0.811, 0.944, 0.956, 0.973 and 0.977 for G1--G5, respectively.}
\label{fig:ed_biosr_ccp}
\end{figure}

\setcounter{extendeddatafigure}{5}
\begin{figure}[p]
\centering
\includegraphics[width=\linewidth,height=0.85\textheight,keepaspectratio]{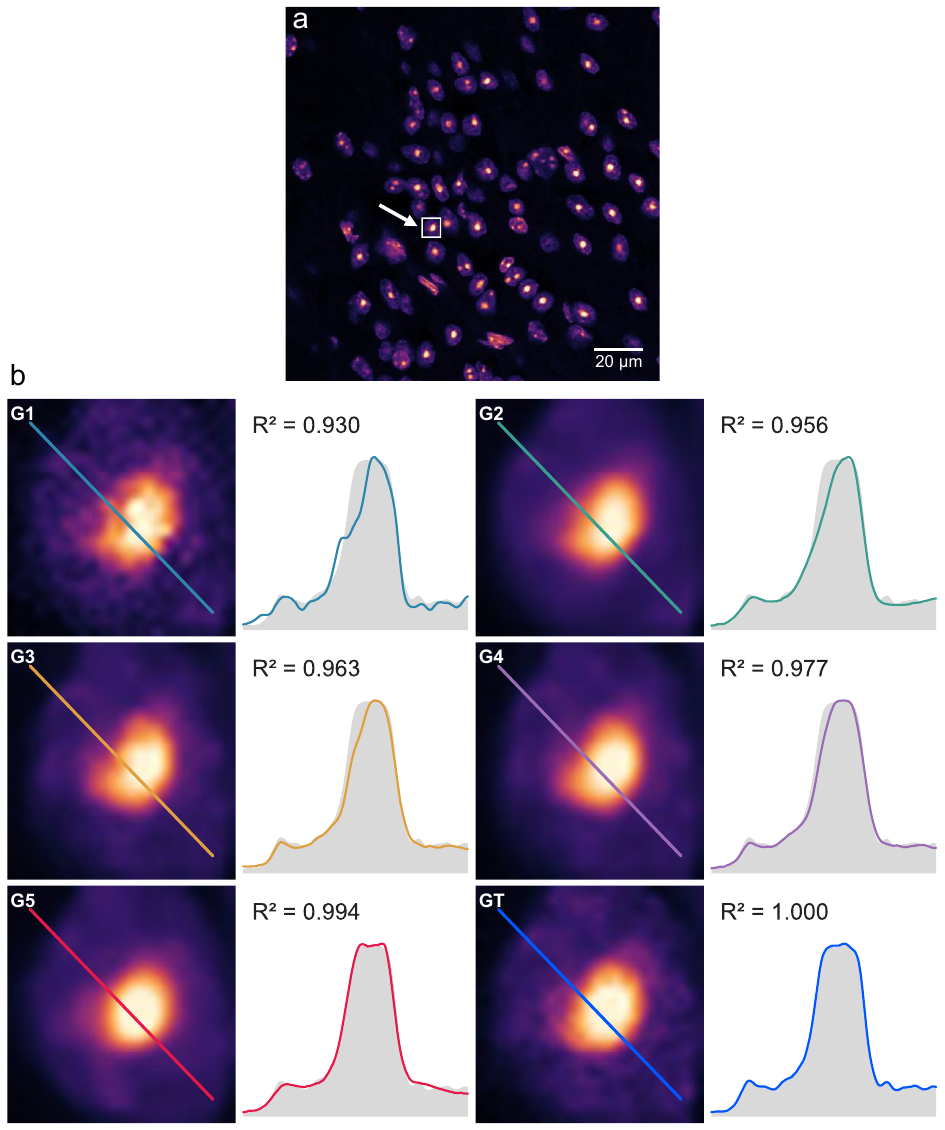}
\caption{\textbf{\textbar{} Generational recovery of a single-cell intracellular peak on a fixed input frame.}
\textbf{a}, Confocal field of view of mouse tissue corresponding to Fig.~\ref{fig:fmd_denoising}j; the arrow and white box mark the selected cell and intracellular bright region evaluated using the same raw input frame and identical crop coordinates for every generation (scale bar, 20~$\mu$m).
\textbf{b}, Magnified G1--G5 outputs and the corresponding multi-frame GT reference, with diagonal intensity profiles (coloured lines) overlaid on GT (gray shading). Profile $R^2$ values for G1--G5 were 0.930, 0.956, 0.963, 0.977 and 0.994, respectively, demonstrating progressive refinement of the intracellular intensity profile under the controlled same-frame comparison.}
\label{fig:ed_fmd_singlecell}
\end{figure}
\clearpage
\endgroup

\begingroup
\renewcommand{\tablename}{Extended Data Table}
\renewcommand{\theHtable}{extended.\arabic{table}}
\setlength{\tabcolsep}{3pt}
\renewcommand{\arraystretch}{1.30}
\begin{table}[p]
\caption{\textbf{\textbar{} Knowledge sources and candidate selection across G1--G5}}
\label{tab:ed_sources}
\begin{tabular*}{\linewidth}{@{\extracolsep{\fill}}lcccccc@{}}
\toprule
& \multicolumn{4}{c}{Knowledge available during architecture generation} & \multicolumn{2}{c}{Panel evaluation} \\
\cmidrule(lr){2-5}\cmidrule(l){6-7}
Generation & \shortstack{Enriched\\full text} & \shortstack{DeepSeek\\distillation} & \shortstack{Expert\\calibration} & \shortstack{Training\\memory} & \shortstack{Mean\\score} & \shortstack{Selected\\candidate} \\
\midrule
G1 & -- & -- & -- & -- & 61.96 & G1-2 \\
G2 & $\checkmark$ & -- & -- & -- & 64.71 & G2-3 \\
G3 & $\checkmark$ & $\checkmark$ & -- & -- & 67.46 & G3-1 \\
G4 & $\checkmark$ & $\checkmark$ & $\checkmark$ & -- & 71.66 & G4-2 \\
G5 & $\checkmark$ & $\checkmark$ & $\checkmark$ & $\checkmark$ & 81.87 & G5-1 \\
\botrule
\end{tabular*}
\par\smallskip
\noindent\raggedright
Scores are averaged across three candidates per generation. The highest-scoring candidate was selected for all three tasks.\par
\end{table}

\begin{table}[p]
\caption{\textbf{\textbar{} Changes in panel scores and PSNR across G1--G5}}
\label{tab:ed_changes}
\setlength{\tabcolsep}{2pt}
\begin{tabular*}{\linewidth}{@{\extracolsep{\fill}}llcccccc@{}}
\toprule
\multicolumn{2}{c}{Architecture generation} & Panel & \multicolumn{5}{c}{$\Delta$PSNR of the selected candidate (dB)} \\
\cmidrule(lr){1-2}\cmidrule(lr){3-3}\cmidrule(l){4-8}
Transition & Added source & \shortstack{$\Delta$Score\\(points)} & BioSR & \shortstack{FMD\\single frame} & \shortstack{STED\\ER} & \shortstack{STED\\MT} & \shortstack{STED\\MitoInner} \\
\midrule
G1 $\to$ G2 & Full text & $+2.75$ & $+3.35$ & $+2.33$ & $+1.22$ & $+0.95$ & $+1.52$ \\
G2 $\to$ G3 & Distillation & $+2.75$ & $+0.53$ & $-0.48$ & $+0.35$ & $+0.22$ & $+0.41$ \\
G3 $\to$ G4 & Expert calibration & $+4.20$ & $+0.55$ & $+0.68$ & $+0.23$ & $+0.16$ & $+0.17$ \\
G4 $\to$ G5 & Training memory & $+10.21$ & $+0.90$ & $+0.28$ & $+0.51$ & $+0.34$ & $+0.16$ \\
\botrule
\end{tabular*}
\par\smallskip
\noindent\raggedright
Changes are calculated from the rounded means.\par
\end{table}
\clearpage
\endgroup

\end{document}